\documentclass[aps,prd,twocolumn,superscriptaddress,nofootinbib,floatfix]{revtex4-2}
\usepackage[dvipsnames]{xcolor}

\usepackage{amsmath,amssymb}
\usepackage{graphicx}
\usepackage[normalem]{ulem}
\usepackage{bm}
\usepackage[colorlinks=true,linkcolor=blue,citecolor=blue,urlcolor=blue]{hyperref}
\usepackage{subcaption}
\usepackage{ragged2e}
\DeclareCaptionJustification{fulljust}{\justifying}
\definecolor{linkblue}{RGB}{0,0,139}
\definecolor{citered}{RGB}{178,34,34}

\usepackage{hyperref}
\hypersetup{
  colorlinks=true,
  linkcolor=linkblue,  
  citecolor=citered,   
  urlcolor=linkblue,   
  filecolor=linkblue
}
\begin{document}
\title{Black hole seeds from self-interacting dark matter I: \\ Gravothermal evolution, the role of baryons and velocity-dependent cross sections}

\author{Roberto Caiozzo}
\email{rcaiozzo@sissa.it}
\affiliation{
Scuola Internazionale Superiore di Studi Avanzati (SISSA), via Bonomea 265, 34136 Trieste, Italy}
\affiliation{Istituto Nazionale di Fisica Nucleare (INFN), Sezione di Trieste, via Valerio 2, 34127 Trieste, Italy}
\affiliation{Gravitation Astroparticle Physics Amsterdam (GRAPPA), 
    University of Amsterdam, 
    Science Park 904, 1098 XH Amsterdam, 
    The Netherlands
	}
\author{Dominic Agius}
\email{dagius@sissa.it}
\affiliation{Istituto Nazionale di Fisica Nucleare (INFN), Sezione di Trieste, via Valerio 2, 34127 Trieste, Italy}
\affiliation{Institute for Fundamental Physics of the Universe (IFPU), via Beirut 2, 34151 Trieste, Italy}
\affiliation{Instituto de Física Corpuscular (IFIC), CSIC‐-Universitat de València, Valencia 46071, Spain}
\author{Daniele Gaggero}

\affiliation{INFN Sezione di Pisa, Polo Fibonacci, Largo B. Pontecorvo 3, 56127 Pisa, Italy}
\author{Gianfranco Bertone}

\affiliation{Gravitation Astroparticle Physics Amsterdam (GRAPPA), 
    University of Amsterdam, 
    Science Park 904, 1098 XH Amsterdam, 
    The Netherlands
	}
\date{\today}

\begin{abstract}
We revisit the gravothermal evolution of self-interacting dark matter (SIDM) halos from core formation to core collapse. 
We present a new numerical code that follows the process deep into the short-mean-free-path (SMFP) regime, and an analytical framework based on self-similar solutions,
and show how the interplay between energy transport, compressional work and mass loss governs the evolution of the system.
We further reassess the role of baryons, finding that they can substantially accelerate the early stages of the evolution, but also delay or even prevent collapse when their potential dominates the SIDM core after its formation. 
Finally, we demonstrate that velocity-dependent cross sections that transition from a constant to $\sigma/m\propto v^{-4}$ above a velocity $v_0$ can substantially speed up the SMFP stage, while leading to a lighter core and a more massive SMFP region at the time of general-relativistic instability.
\end{abstract}

\maketitle

\section{Introduction}

\label{sec:intro}

The inner structure of dark matter halos provides an opportunity to probe the non-gravitational properties of dark matter~\cite{Tulin:2017ara,Bullock:2017xww,Buckley:2017ijx,Adhikari:2022sbh}.  
Numerical simulations based on the collisionless cold dark matter (CDM) paradigm typically produce {\it cuspy} halos whose density distributions are well described by universal fitting functions such as the Navarro--Frenk--White and Einasto profiles~\cite{Navarro_1996,Einasto1965, Navarro:2003ew}. 
On the other hand, observations of galaxies display a broader range of inner mass distributions. Many dwarf and low-surface-brightness galaxies feature approximately constant-density cores~\cite{Moore:1994yx,Flores:1994gz,McGaugh:1998tq,Cote:2000,deBlok:2001hbg} (see Ref.~\cite{deBlok:2009sp} for a review), whereas others have steeply rising rotation curves indicative of high central densities~\cite{Oman:2015xda,Read:2018fxs}.
These observations suggest that dark matter may not be collisionless, but may instead undergo appreciable self-scattering~\cite{Spergel:1999mh}. 

Self-interacting dark matter (SIDM) redistributes energy within halos, modifying their inner structure while preserving the successful large-scale properties of CDM~\cite{Rocha:2012jg,Tulin:2017ara,Adhikari:2022sbh}. The associated phenomenology may explain the observed diversity through the interplay of baryons, halo concentration, and the stage of gravothermal evolution reached by each galaxy, potentially accommodating both diffuse cores and dense central configurations~\cite{Kamada2017,Ren:2018jpt,Zavala:2019sjk,Kahlhoefer:2019oyt,Nadler:2023nrd,Roberts:2024uyw}. 
In this context, the velocity dependence of the self-interaction cross section may play a crucial role, where a cross section that decreases with relative velocity allows for the reproduction of dwarf galaxy data while keeping self-interactions weaker in larger systems characterized by larger velocities, such as galaxy clusters~\cite{LoebWeiner2011,Kaplinghat:2015aga,Sagunski:2020spe}. A prototypical particle-physics realization of these scenarios is, for instance, a dark sector in which dark matter scatters through the exchange of a light mediator, such as a dark photon or a scalar, in which case the cross section falls as $v^{-4}$ at high velocity~\cite{Tulin:2013teo,KaplinghatTulinYu2014,Correa:2020qam}.
Although baryonic feedback, and uncertainties in the interpretation of galactic kinematics remain important caveats~\cite{Pontzen:2012,Oman:2017vkl,Santos-Santos:2019vrw}, the combined core--cusp and diversity problems provide a strong motivation to investigate the full gravothermal evolution of SIDM halos~\cite{Tulin:2017ara,Adhikari:2022sbh}.

A key feature of SIDM halos is that their cores can undergo a phase of runaway contraction and heating, becoming increasingly dense and compact. This phenomenon was initially established in the study of self-gravitating stellar systems~\cite{Antonov1962}, and later named the ``gravothermal catastrophe'' in this context~\cite{Lynden-Bell:1968awc,Lynden-Bell:1980xip}. Its relevance to SIDM halos was already recognized in Ref.~\cite{Spergel:1999mh}, where the collapse times were estimated to exceed the age of the Universe for the cross sections and halos considered in that work. Later, the gravothermal collapse of SIDM halos was modeled within a conducting-fluid framework by Balberg, Shapiro and Inagaki~\cite{Balberg:2002ue}. This framework has since been calibrated against $N$-body simulations~\cite{Koda:2011yb,Essig:2018pzq,Mace:2025fuz}, and extended to velocity-dependent cross sections~\cite{Outmezguine:2022bhq,Yang:2022zkd,Gad-Nasr:2023gvf}. In the conducting-fluid framework, the core typically evolves from an initial long-mean-free-path (LMFP) regime, in which the isothermal core forms, into a short-mean-free-path (SMFP) regime at late times, as already noted in Refs.~\cite{Balberg:2001qg,Balberg:2002ue}.

Several recent studies have revisited both the transition between the two regimes~\cite{Gurian:2025zpc,Gurian:2026tcr,vandenBosch:2026iyn}, and the late stage SMFP evolution, showing that the collapse can slow in this regime, and that the core continues to lose mass until the onset of the general relativistic instability~\cite{Gad-Nasr:2023gvf,Gu2026,vandenBosch:2026iyn}. Accurately resolving the late-time SMFP evolution is one of the main motivations for this work. The late stage of evolution is of particular interest since it can result in the formation of a black hole. At late times, the core contracts and heats up, eventually resulting in a late-stage instability, at which point general relativistic (GR) corrections become important~\cite{Chandrasekhar1964}. Balberg and Shapiro identified the GR instability as a mechanism to form black holes in SIDM halos~\cite{Balberg:2001qg}. Pollack, Spergel, and Steinhardt subsequently developed a related scenario in which a subdominant, strongly self-interacting dark matter component collapses into BH seeds early enough to support the growth of high-redshift quasars~\cite{Pollack:2014rja}.

These seeds may have important cosmological consequences, especially given that massive black holes have been observed at early times. A high-redshift quasar with supermassive black hole of mass $\sim 10^9\,M_{\odot}$ has been observed at redshift $7.5$~\cite{Banados:2017unc}, which has proven challenging to explain without massive seeds or prolonged super-Eddington accretion~\cite{Inayoshi:2019fun}. More recently, JWST has observed an abundant population of  compact red sources with comoving number density peaking at redshifts $z \sim 5$--$7$~\cite{Matthee:2023utn,Greene_2024,Kocevski:2025ApJ}. Their masses were initially estimated to be $\sim10^{7}$--$10^{9}\,M_\odot$~\cite{Matthee:2023utn,Greene_2024}, well above the local relation with stellar mass~\cite{Pacucci:2023oci}. Masses up to three orders of magnitude lower have since been proposed~\cite{Naidu:2025rpo,Rusakov_2026}, and remain debated~\cite{Juod_balis_2026}.

A central question is whether the same cross section that resolves the core-cusp and diversity problems can also induce an early enough gravothermal collapse to produce sufficiently massive seeds that can explain these objects. 
In this context, Feng, Yu, and Zhong showed that a concentrated baryonic potential can substantially accelerate SIDM gravothermal evolution, allowing seeds to form early enough to grow into the SMBHs observed at high redshift~\cite{Feng:2020kxv}. 
More recently, the same authors proposed that baryon-boosted SIDM collapse, followed by dark matter accretion onto the resulting seeds, could explain the population of Little Red Dots observed by JWST~\cite{Feng:2025rzf}.
These proposed connections between SIDM gravothermal collapse and the massive black holes observed with JWST motivate a comprehensive quantitative assessment of the seed-formation process.

In this work, we develop a new numerical framework designed to solve the gravothermal equations with high accuracy within the conducting-fluid approximation, following the core's mass and energy evolution across the LMFP and SMFP regimes. Where numerical evolution becomes intractable, we extrapolate our solutions using semi-analytical extrapolations based on self-similarity, to determine the complete evolution of the system. In particular, we examine how mass loss during contraction, velocity-dependent cross sections, and the gravitational influence of baryons affect two quantities that are crucial to the viability of this mechanism: {\it (i)} the total elapsed time from the initial halo configuration to the onset of general-relativistic instability, and {\it (ii)} the final core mass. 
By determining their dependence on the self-interaction cross section and external baryonic potential, we assess the competing requirements of rapid collapse on the one hand and sufficient mass retention on the other hand, in order to provide a sufficiently massive seed for subsequent black-hole growth and quasar formation. 

In a forthcoming companion paper we will assess whether the observed high redshift supermassive black hole data can be accommodated within this scenario for reasonable initial halo masses and interaction cross sections.

The present work is structured as follows.
In Sec.~\ref{sec:gravothermal} we describe the gravothermal framework, including a new prescription for the gravitational scale height. In Sec.~\ref{sec:code} we present our new code and its numerical approach. In Sec.~\ref{sec:constant} we study the evolution of an NFW halo with a constant cross section, detailing how the core evolves in the LMFP and SMFP regimes. In Sec.~\ref{sec:baryons} we add a static baryonic potential, showing that it can substantially accelerate the early evolution, but can also delay or even prevent collapse once it dominates the potential of the SIDM core. In Sec.~\ref{sec:vdcs} we consider velocity-dependent cross sections that turn over from constant to $\sigma/m \propto v^{-4}$ above a velocity $v_0$. These speed up the SMFP stage and lead to a lighter core and a more massive SMFP region at the GR instability. The appendices detail the numerical algorithm (App.~\ref{app:algorithm}), show that isothermal cores are stable in a dominant external potential (App.~\ref{app:stability}), derive the self-similar solutions (App.~\ref{app:self-sim}), and construct the semi-analytic expressions for $t_{\rm GR}$ and $M_{\rm GR}$ (App.~\ref{app:semi_analytic}).

\section{The gravothermal framework}
\label{sec:gravothermal}
An SIDM halo can be described as a self-gravitating conducting fluid, governed by the gravothermal equations~\cite{Balberg:2002ue}. Here, we review the gravothermal catastrophe and this formalism, and then introduce a new prescription for the gravitational scale height. This generalizes the standard prescription, and thus remains valid in the presence of external potentials, including baryons, which we study in Sec.~\ref{sec:baryons}. Finally, we define the core radius, which we later use to characterize the core as the halo evolves.

\subsection{The gravothermal catastrophe of self-gravitating systems }
The gravothermal catastrophe can be triggered within an astrophysical system when a self-gravitating region that conducts heat becomes sufficiently centrally concentrated. Outward heat transport then causes the self-gravitating core to contract and heat in a runaway process, with the central density and temperature eventually diverging. 

The thermodynamic foundations of this process were established by Antonov, who considered a classical self-gravitating gas confined within a rigid insulating spherical boundary at fixed total mass $M$, energy $E$, and radius $R$~\cite{Antonov1962}. Although the entropy has no global maximum, local maxima exist and correspond to isothermal spheres. These equilibria become unstable when the density contrast between the center and boundary exceeds $\rho(0)/\rho(R)\simeq709$~\cite{Antonov1962}. Crucially this is only true when the system is fully self-gravitating and the condition for instability can shift or even disappear in the presence of external forces as we will discuss in Sec.~\ref{sec:baryons}.

Later, Lynden-Bell and Wood realized that the trigger of the instability can be understood in terms of the negative heat capacity of self-gravitating systems~\cite{Lynden-Bell:1968awc}.\footnote{They also showed that no stable equilibrium exists in the canonical and isoenthalpic–isobaric ensembles, given that the density contrast is steep enough with a value that depends on the chosen ensemble. Ebert had already shown this for the isothermal–isobaric ensemble~\cite{Ebert1955}.} For a Newtonian system in virial equilibrium, with negligible surface-pressure and external-potential contributions, the virial theorem becomes
\begin{equation}
    2\mathcal{K}+U=E+\mathcal{K}=0\;\implies\; C_V \equiv\frac{\partial E}{\partial T_\mathcal{K}}=-\frac{3}{2}Nk_B \, ,\label{eq:virial_heatcapacity}
\end{equation}
where $\mathcal{K}$ and $U$ are the kinetic and potential energies and $T_\mathcal{K}\equiv2\mathcal{K}/(3Nk_B)$ is the kinetic temperature. The fact that $C_V < 0$ implies that removing energy from the system along any sequence of virialized configurations leads to an {\it increase} in its kinetic temperature (assuming fixed particle number).

Negative heat capacity alone does not imply instability: the response of the surrounding heat reservoir plays a crucial role. 
In fact, in a simple core--halo description of the system, a core with heat capacity $C_{\rm c}<0$ exchanges energy with an envelope with $C_{\rm h}>0$. 
If $C_{\rm h} < |C_{\rm c}|$, an outward heat transfer raises the envelope temperature more than that of the core, so any perturbation gets damped to a new stable isothermal configuration. In the opposite situation, the resulting feedback drives self-reinforced core contraction and increasing central density, leading to the gravothermal catastrophe (see Ref.~\cite{Lynden-Bell:1998pzh} for a review).

\subsection{The conducting fluid formalism}

The gravitational evolution of an energy-conducting self-gravitating fluid can be formalized via the so-called gravothermal equations~\cite{Lynden-Bell:1980xip}
\begin{align}
\label{eq:gravothermal-1} \frac{\partial M}{\partial r} &= 4\pi r^2 \rho \, , \\
\label{eq:gravothermal-2} \frac{\partial (\rho v^2)}{\partial r} &= -G \frac{M \rho}{r^2}   \, ,\\
\label{eq:gravothermal-3} \frac{L}{4\pi r^2} &= -\kappa \frac{\partial T}{\partial r}  \, , \\
\label{eq:gravothermal-4} \frac{\partial L}{\partial r} &= -4\pi r^2 \rho v^2 \left(\frac{\partial}{\partial t}\right)_M \log\left(\frac{v^3}{\rho}\right) \, ,
\end{align}
where $M$ is the mass enclosed within radius $r$, $\rho$ is the mass density, $v$ is the one-dimensional velocity dispersion, $G$ is the gravitational constant, $L$ is the luminosity, $t$ is time, $T=mv^2/k_B$ is the local effective temperature for a system of particles with mass $m$, and $\kappa$ is the thermal conductivity which encodes the specifics of the microphysics being considered. The subscript $M$ indicates a Lagrangian time derivative taken at constant enclosed mass.
The equations represent in order: \eqref{eq:gravothermal-1} mass continuity, \eqref{eq:gravothermal-2} hydrostatic equilibrium, \eqref{eq:gravothermal-3} heat conduction, and \eqref{eq:gravothermal-4} energy conservation, with $\log(v^3/\rho)$ being the entropy-like function that reverts to the specific entropy of a monatomic ideal gas whenever the local velocity distribution becomes Maxwellian. 

This system of equations is valid in the quasistatic approximation, i.e., so long as the timescale for hydrostatic readjustment is short compared to the timescale over which heat transport changes the halo structure, and it assumes spherical symmetry and isotropic velocity dispersion. Within the models studied in this paper we computed the ratio of dynamical to conduction timescales and verified that the quasistatic approximation always holds after the rapid core formation phase has ended.

As we briefly summarized in the introduction, the gravothermal formalism was adapted to SIDM systems by Balberg, Shapiro, and Inagaki~\cite{Balberg:2002ue}, who considered isolated, spherical halos composed of a single particle species subject to elastic scattering with a constant cross section. Their analysis demonstrated the process of runaway core collapse, providing the basis for the black-hole formation mechanism developed in Ref.~\cite{Balberg:2001qg}. 
In this scenario, gravothermal evolution drives the core towards a GR instability when central velocity dispersion reaches $v_{\rm c}\sim0.3\,c$ (see Ref.~\cite{Feng:2021rst} for a  derivation of this criterion). 
For the halo models considered in Ref.~\cite{Balberg:2001qg}, the estimated seed masses were $\sim 10^{-8}$--$10^{-6}$ of the total halo mass. The conducting-fluid description outlined above provides an approximate framework to model the preceding non-relativistic, quasi-static evolution. 

In the following, SIDM is described as an ideal, nonrelativistic gas of particles of mass $m$, with isotropic pressure $P=\rho v^2$ and kinetic temperature $k_BT=mv^2$, where $v$ is the one-dimensional velocity dispersion. 
Heat transport is modeled through an {\it effective conductivity}, $\kappa$, with distinct LMFP and SMFP limits, corresponding to a collisional mean free path, $\lambda=m/\rho \sigma$, much larger or much smaller, respectively, than the gravitational scale height $H$, which characterizes the typical radial extent of particle orbits at a given radius. The standard approach is to interpolate between the two regimes via the harmonic mean~\cite{Balberg:2001qg}
\begin{equation}
    \frac{1}{\kappa}=\frac{1}{\kappa_{\rm LMFP}}+\frac{1}{\kappa_{\rm SMFP}} \, ,
    \label{eq:kappa_conductivity}
\end{equation}
where $\kappa_{\rm LMFP}$ and $\kappa_{\rm SMFP}$ are the conductivities in each respective regime.\footnote{ A different interpolation formula that can better match N-body simulation results has been proposed in Ref.~\cite{vandenBosch:2026iyn}. However, for this study we adhere to the harmonic mean to remain consistent with the literature, and note that our updated scale height leads to qualitatively similar results to their updated interpolation.}

In the LMFP regime, $\lambda\gg H$, particles complete many orbits between collisions. The effective radial transport scale is then set by their orbital excursions, represented by $H$, rather than by $\lambda$. With a collision timescale $t_c\sim m/(\rho\sigma v)$, the conductivity is given by
\begin{equation}
    \kappa_{\rm LMFP}=\mathcal{C}k_B \left(\frac{\rho H} m\right)^2 {v\sigma}\, ,
\label{eq:kLMFP}    
\end{equation}
where $\mathcal{C}$ is a constant that has to be evaluated from numerical simulations. In this regime, more collisions facilitate the energy exchange between particles without shortening the typical length traveled between collisions, hence the linear proportionality with respect to $\sigma$.

In the SMFP regime, $\lambda\ll H$, collisions establish approximate local thermal equilibrium, and heat transport occurs in the diffusive regime. 
The Chapman--Enskog calculation for hard-sphere scattering gives
\begin{equation}
\kappa_{\rm SMFP}\simeq 2.13\,\frac{k_Bv}{\sigma},
\label{eq:k_SMFP}
\end{equation}
where we have included higher-order corrections~\cite{ChapmanCowling1939,PekerisAlterman1957}. 
The inverse proportionality with respect to $\sigma$ reflects the fact that more frequent collisions shorten the distance over which a particle carries excess energy and slow down macroscopic heat transfer.

Lynden-Bell and Eggleton first computed $H$ by using the local Jeans length~\cite{Lynden-Bell:1980xip}, which gives
\begin{equation}
    H_{\rm L}=\frac {v}{\sqrt{4\pi G\rho}},
    \label{eq:local_H}
\end{equation}
and this became the standard in much of the following literature, with corresponding $\mathcal{C}_{\rm L}=2.55 $ calibrated from numerical simulations~\cite{Zhong:2023yzk}. This is a reasonable criterion for self-gravitating systems which have density slopes shallower than $\sim3$. 
However, if there is an external potential, which is relevant in the context of baryons~\cite{Feng:2020kxv,Feng:2025rzf}, if a central black hole dominates the potential~\cite{Shapiro:2014oha,Shapiro:2018vju}, or if the density slope becomes much steeper than 3, as is the case for constant cross section SMFP cores~\cite{Balberg:2001qg}, then the local quantities alone cannot describe the orbital dynamics of the SIDM particles. We now introduce a new  prescription that accounts for this.

\subsection{The gravitational scale height}
\label{ssec:scale_height}
The local scale height, Eq.~\eqref{eq:local_H}, depends only on the local dark-matter density. However, the particle orbits are determined by the gravitational field of the total enclosed mass, including dark matter  and any additional components such as baryons. This is especially important whenever a concentrated central mass dominates the potential. 
We therefore introduce a new definition for $H$ in terms of the enclosed mass.

Physically, $H$ is the radial distance a particle covers before gravity turns it around. Hence, locally, $H\sim v/\Omega$ where $\Omega$ is the typical orbital frequency.
In a spherical system the characteristic orbital time is set, up to order-unity factors, by the mass enclosed at a given radius~\cite{Binney2008}.  We therefore take $\Omega$ to be the local circular frequency and fix the order-unity factor so as to replicate Eq.~\eqref{eq:local_H} in the constant density limit. This gives
\begin{equation}
    H = \frac{v r^{3/2}}{\sqrt{3 G M(r)}}
      = \frac{v}{\sqrt{4 \pi G \bar{\rho}(r)}}\,,
\label{eq:scale_height_total_mass}
\end{equation}
where in the limit of a uniform core, we recover the original scale height $H_{\rm L}$.\footnote{It also correctly reproduces the appropriate central black hole scaling discussed in Ref.~\cite{Shapiro:2014oha}.} 

We implement this definition in the following analysis. The two prescriptions are equivalent up to a constant prefactor for self-gravitating power-law slopes less steep than $\sim 3$. In order to correctly reproduce the collapse times obtained with $H_{\rm L}$ in baryon-free, purely LMFP setup, we therefore compensate by choosing $\mathcal{C} = 8.07$ in Eq.~\eqref{eq:kLMFP} such that the results match exactly. 
This comparison fixes the normalization but does not independently validate the prescription in other potentials or transport regimes. We treat $\mathcal{C}$ as constant, although it may depend on the potential and scattering model; assessing this dependence would require a dedicated study with N-body simulations, which we leave for future work.

Since the LMFP and SMFP regimes have different conductivities and thus exhibit different behaviours, it is helpful to distinguish between each regime. To do so, we use the local Knudsen number, $K_n$, given by
\begin{equation}
\label{eq:Knudsen}
    { K_n}\equiv \frac \lambda H =\frac{\sqrt {3GM(r)}}{\rho\hat\sigma vr^{3/2}},
\end{equation}
where we have introduced the cross section per unit mass $\hat\sigma=\sigma/m$. The LMFP and SMFP regimes correspond to $K_n>1$ and $K_n<1$, respectively.

We divide the system into three regions. The \emph{core} is the central thermalized region of approximate constant density and temperature within the radius $r = r_c$ (which we define below). As the core contracts, it leaves behind shells that once belonged to it, and we call the region formed by this shed material the \emph{atmosphere}. Its structure is set by the  evolution of the core rather than by the initial conditions. Beyond it lies the \emph{halo}, which approximately retains its initial profile.

\subsection{Defining the core radius}
\label{ssec:characterizing_core}
The radius distinguishing the core from the surrounding system is not strictly well-defined. To remain consistent with the literature, we take the core radius, $r_c$, to be the King radius~\cite{King:1966}
\begin{equation}
    r_c=\frac{3v_c}{\sqrt{4\pi G\rho_c}}\;,
\end{equation}
where $v_c=v(0)$ and $\rho_c=\rho(0)$ are the central velocity dispersion and density. This is the radius at which the density of an isothermal sphere has dropped by a factor $\sim e$, valid in the limit where the core is self-gravitating and other gravitational sources can be ignored. In our fluid calculations, it remains between a factor of 2.5--3 for most of the collapse, consistent with the isothermal factor above. We note here that $r_c$ is the only length scale, up to a numerical factor, that can be built from the central quantities, which makes it a convenient mathematical tool for the self-similar descriptions that we derive in App.~\ref{app:self-sim}.

\section{The code algorithm}
\label{sec:code}
\begin{figure}[t]
    {\centering
    \includegraphics[width=\linewidth]{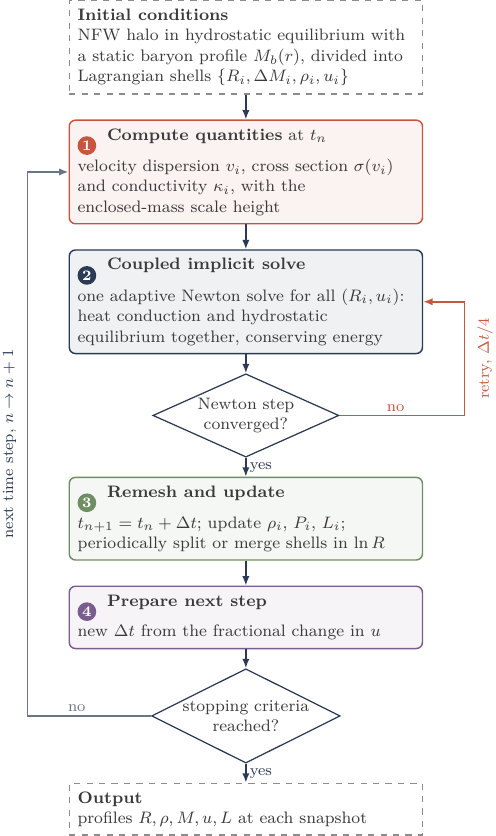}}
\caption{\textbf{Flowchart of one time step of our updated gravothermal code.} Starting from an SIDM halo divided into Lagrangian shells, each step (1)~computes the velocity dispersion, cross section and conductivity of each shell, (2)~solves heat conduction and hydrostatic equilibrium together in a single implicit, adaptive Newton solve, which is what allows it to resolve dense baryonic profiles (if the Newton step fails to converge, it is retried with $\Delta t/4$), (3)~advances the time and periodically remeshes the shells, and (4)~sets the next time step.  The loop repeats until a user-defined stopping condition is met.}
    \label{fig:code_pipeline}
\end{figure}
To describe the evolution of SIDM halos, we solve the gravothermal equations, Eqs.~\eqref{eq:gravothermal-1}--\eqref{eq:gravothermal-4}, with our own numerical code. It is adapted from the publicly available code \texttt{gravothermal}~\cite{Feng:2025rzf}, whose algorithm follows the approach of Refs.~\cite{Balberg:2002ue,Pollack:2014rja,Essig:2018pzq,Feng:2020kxv,Zhong:2023yzk}. Similar to the implementation in those codes, the halo is divided into spherical Lagrangian shells of fixed mass, and each time step follows the heat conduction between neighboring shells and the restoration of hydrostatic equilibrium. We have, however, made 
several key upgrades (see Fig.~\ref{fig:code_pipeline}, and App.~\ref{app:algorithm} for more details). \textit{(i)} We upgrade the conduction step solver from an explicit to implicit algorithm using a backward-Euler scheme, which has the benefit of being unconditionally stable. \textit{(ii)} To ensure conservation of energy at every step, and at every shell, we solve both Eq.~\eqref{eq:gravothermal-2} and Eq.~\eqref{eq:gravothermal-4} in the same coupled step, via Newton iteration. This enforces that the change in internal energy of each shell is equal to the heat conducted into it minus the work it does, together with hydrostatic equilibrium. \textit{(iii)} Each Newton update $(\delta r_i,\delta u_i)$ is accepted only if it reduces the norm of the residual, otherwise both $\delta r_i$ and $\delta u_i$ are halved until it does. We perform up to 30 Newton iterations, and the result is considered converged when the maximum normalised residual falls below a user-defined criterion. Otherwise, the step is retried with the time step reduced by a factor of 4. \textit{(iv)} We reduce the numerical cost of solving the linear system for $n$ shells to $\mathcal{O}(n)$. In particular, since each shell couples only to its nearest neighbors, the Jacobian of the linear system contains mostly zero entries, with non-zero entries only appearing in a banded diagonal, which we solve using banded Gaussian elimination at a cost of $\mathcal{O}(n)$, compared to $\mathcal{O}(n^3)$  which occurs when this symmetry is not exploited. \textit{(v)} We use an adaptive Lagrangian mass grid to ensure that shells that become too wide or too narrow in $\ln r$ are split or merged respectively (see App.~\ref{app:algorithm} for details). This is particularly useful since it allows us to resolve steep gradients during the gravothermal collapse, while merging unnecessarily dense shells.

Together, these upgrades make our code faster and more efficient than previous gravothermal equation solvers, allowing us to probe much further into the gravothermal collapse and at much higher resolution.  Further details on the code and these upgrades are provided in App.~\ref{app:algorithm}.

We note here that our new code is still computationally limited for some  halo setups, unable to evolve all the way to the onset of the GR instability. In particular, constant cross sections and very dense baryon setups can cause very steep gradients in both density and temperature. The shells in these regions with steep gradients hold very little mass compared to the adjacent ones at smaller radii. This feature, together with the high luminosity from the steep temperature gradients causes these shells to have considerably smaller conduction times, $\Delta t$, than the core shells. Therefore, the number of steps needed to resolve both the core shells and these light shells becomes prohibitively large and the code effectively stalls. On the other hand choosing a longer timescale to move past this stalling can cause these light shells to exhibit spurious features. Since the core can interact with these outer regions, as discussed below, this could cause numerical errors to accumulate over the evolution. Moving beyond these numerical limitations requires the use of the semi-analytical extrapolation developed in Sec.~\ref{sec:constant}.

In what follows, we refer to the numerical solutions obtained with our code as \emph{runs}.

\section{Constant cross sections}
\label{sec:constant}
\begin{figure*}[t]
    \centering
    \includegraphics[width=\textwidth]{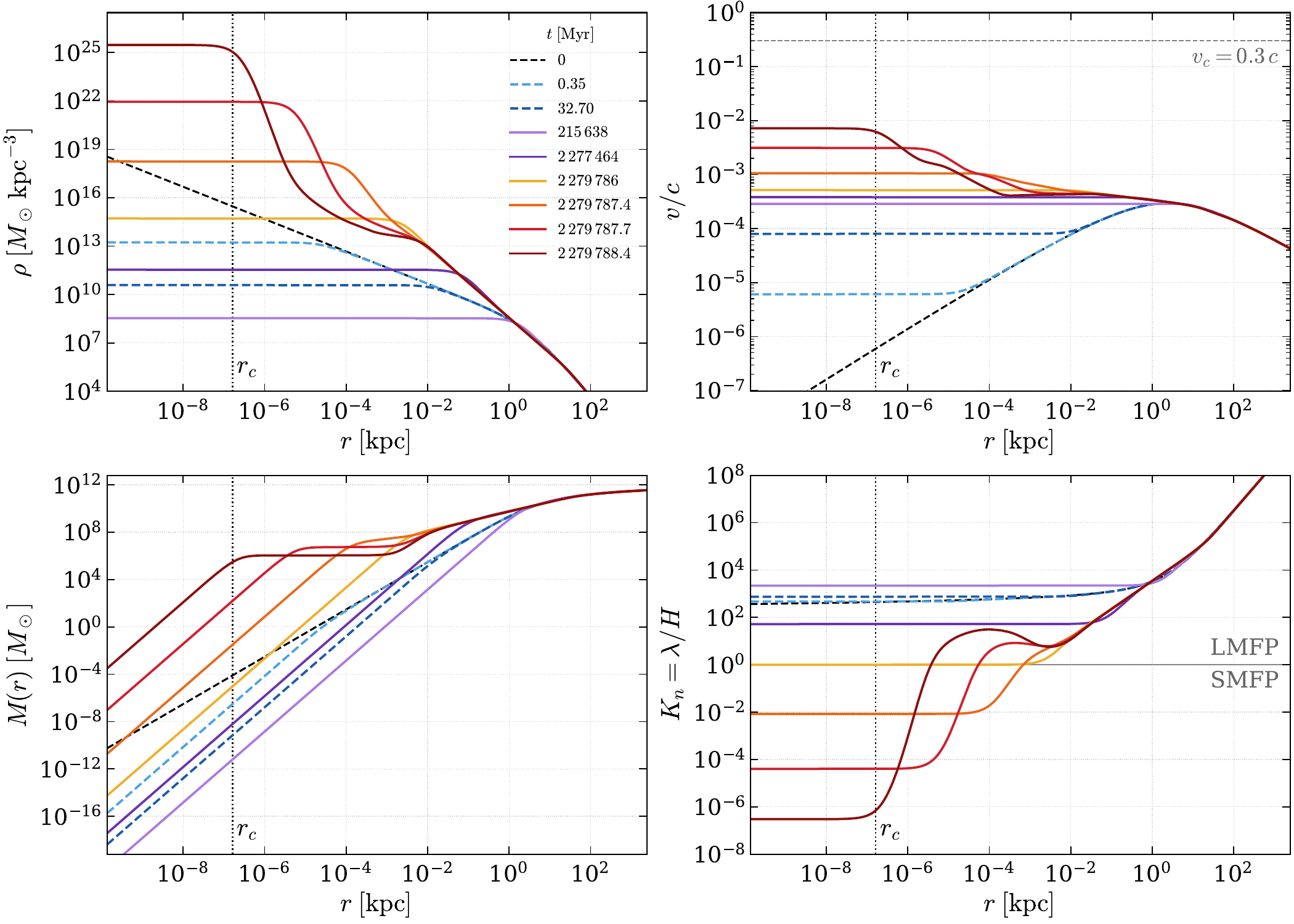}
    \caption{\textbf{\boldmath Gravothermal evolution of the benchmark halo with a constant cross section.} The halo has $M_{200}=4\times10^{10}\,M_\odot$ at $z=10$ and $c=3$, with $\hat\sigma=0.01\,\mathrm{cm^2/g}$. \emph{Top left:} density $\rho(r)$; \emph{top right:} 1D velocity dispersion $v(r)$ in units of $c$; \emph{bottom left:} enclosed SIDM mass $M(r)$; \emph{bottom right:} local Knudsen number $K_n$. The horizontal grey line at $K_n=1$ separates the LMFP ($K_n>1$) and SMFP ($K_n<1$) regimes. The black dashed curve is the initial NFW profile in hydrostatic equilibrium. Coloured curves are later snapshots, from blue (early) to red (late), with times given in the legend of the top-left panel. Dashed snapshots belong to the core-formation phase, up to the minimum central density. Solid snapshots belong to the gravothermal collapse phase. The vertical dotted line marks the King radius $r_c$ of the final snapshot. We note that the feature of a late time bump in $K_n$ at $r \sim 10^{-4}$~kpc and the corresponding dip in $v$ arises because of the negative heat capacity of the region outside the steep density of the core, such that heat flowing into the shells at these radii causes them to cool.  }
     \label{fig:grav_ev}
\end{figure*}

In this section we apply our gravothermal framework to the evolution of an initially virialized, spherically symmetric SIDM halo, with a constant self-interaction cross section. As initial conditions, we assume that DM self-interactions have not substantially modified the halo structure during its formation and initial assembly history, and adopt as a benchmark the Navarro–Frenk–White (NFW)  profile, as found in collisionless cosmological simulations~\cite{Navarro_1996}. This has the density profile
\begin{equation}
    \rho(r) = \frac{\rho_s}{(r/r_s)\left(1+r/r_s\right)^2}\;,
    \label{eq:nfw}
\end{equation}
where $r_s$ and $\rho_s$ are the scale radius and density, respectively. The initial velocity dispersion is then set by imposing hydrostatic equilibrium. We note that the choice of initial profile will have minimal effects on the halo evolution as the central region of the halo will always first thermalize into a constant density core on a timescale much shorter than the time to gravothermal collapse~\cite{Lynden-Bell:1980xip,Balberg:2001qg,Feng:2025rzf}. 

Generically, and irrespective of the initial structure of the dark matter halo, self-interactions cause the inner regions to first thermalize into an isothermal core. The thermalized core then grows slowly in mass and size while its central density decreases. Once the core has grown sufficiently in mass, the gravothermal instability is triggered and the core starts to contract and heat up, conducting heat to the surrounding halo and losing its mass. 

Figure~\ref{fig:grav_ev} illustrates this evolution using our code. We use a benchmark NFW halo, initialized with a virial mass $M_{200}=4\times10^{10}\,{\mathrm M_\odot}$ and concentration $c=3$ at $z=10$; we use this benchmark halo several times in this work.
The corresponding scale parameters are $r_s=3.2\, {\mathrm{kpc}}$ and $\rho_s=1.48 \times10^8 \,{\mathrm M_\odot \,\mathrm{kpc}^{-3}}$, and we adopt a constant scattering cross section per unit mass $\hat{\sigma}=0.01\,\,\mathrm{cm^2/g}$. 

The four panels show: radial profiles of the density, one-dimensional velocity dispersion, enclosed SIDM mass, and Knudsen number at selected times. 
The black dashed curves represent the initial equilibrium configuration, while the colored curves trace the subsequent evolution from early (blue) to late (red) times.

The dashed snapshots show the core-formation phase, characterized by inward heat transport. In this epoch, the initial cusp is transformed into an approximately isothermal, constant-density core. 
The central density reaches its minimum at $t\simeq 2.2 \times10^5\,\,\mathrm{Myr}$, and this time marks the transition from core formation to gravothermal collapse. 
In the latter epoch (shown by a sequence of solid red-shaded curves) the core becomes progressively denser and hotter, while its overall mass decreases. 
The initial part of the collapse proceeds in the LMFP limit. 
As contraction proceeds, the central mean-free-path decreases with respect to the gravitational scale height, and the core enters the SMFP regime when the central Knudsen number $K_{n,c}\equiv K_n(r=0)$ falls below unity. The code eventually stalls for this combination of parameters when the velocity dispersion of the core reaches $\simeq 0.007\, c$ (see the top right panel of Fig.~\ref{fig:grav_ev}), since the steep gradients just outside the core require increasingly shorter time steps to resolve. This motivates our use of self-similar solutions to extrapolate the remaining evolution to the GR instability at $v = 0.3 \, c$. The details of this extrapolation will be presented in Sec.~\ref{ssec:core_evolution}.

In what follows, we provide a complete description of the time evolution of the core properties, with a focus on the central velocity dispersion and the associated mass loss. Most of the evolution is accurately computed with our numerical framework. However, in order to capture the very late-time SMFP evolution, which our code cannot resolve, we show that SMFP cores asymptotically approach a self-similar solution. A self-similar solution is one in which the core keeps the same shape as it evolves, its density and velocity profiles are simply rescaled in size and amplitude over time, so the entire evolution is captured by a few scaling relations; in App.~\ref{app:self-sim} we detail how these solutions are derived for each regime. Once the core behaves approximately self-similarly its scalings become fixed which allows for an accurate prescription for the late-time evolution. 

Combining the results of our numerical code and the self-similar prescriptions, we can  characterize 
two key quantities central to our analysis. These quantities are: {(\it i)} the total elapsed time to instability and {(\it ii)} the final core mass, which set the formation epoch and estimated mass of the black-hole seed.

\subsection{Energy and Mass Evolution of Self-Gravitating Cores}

In order to build the intuition behind our analytic extrapolation, it is useful to first understand how work, heat and mass loss contribute to the energy and mass evolution. To do so, a natural tool is the $\zeta$ parameter, first introduced in Ref.~\cite{Balberg:2001qg} as
\begin{equation}
 \zeta\ = \,  \frac{d \ln |E_c|}{d \ln M_c }\;,
  \label{eq:zeta_def}
\end{equation}
where $M_c$ is the mass enclosed within the core radius $r_c$ and
\begin{equation}
\begin{aligned}
E_c&=\mathcal{K}_c+U_c \, ,\\
&=4\pi\int_{0}^{r_{c}}\left(\tfrac32v^2(r)-\frac{G\,M(r)}{r}\right)\rho(r)\,r^2\,dr\,,
\end{aligned}
\label{eq:Ec_def}
\end{equation}
is the sum of the  kinetic energy, $\mathcal{K}_c$, and the gravitational self-binding energy, $U_c$, of the mass contained within $r_c$, excluding any gravitational interaction with the surrounding halo. The parameter $\zeta$ relates the change in the core's mass to the change in its energy, and allows for a description of how the core mass evolves with its temperature. With our choice of $r_c$, $E_c$ is always positive. For a hydrostatic sphere with surface pressure $P_c=P(r_c)$ the virial theorem gives that
\begin{equation}
E_c=4\pi r_c^3P_c-\mathcal{K}_c\;,
\end{equation}
such that at the King radius the pressure is large enough to ensure that the first term dominates. 

To interpret the different values of $\zeta$ it is useful to write the energy balance of the core as
\begin{equation}
\begin{aligned}
    \frac{dE_c}{dt} &=-L_c-4\pi r_c^2P_c\left.\frac{\partial r}{\partial t}\right|_{M_c} \\
 &+\left(\tfrac32 v(r_c)^2-\frac{GM_c}{r_c}\right)\frac{dM_c}{dt}\;,
\end{aligned}
\label{eq:core_budget}
\end{equation}
where we have used the shorthand $L_c=L(r_c)$, and the three terms are, in order, the heat conducted out through $r_c$, the $P\,dV$ work done at the boundary, and the energy carried by the mass crossing it. For a nearly isothermal core, $ \tfrac 32v^2(r_c)\simeq GM_c/r_c$, so each unit of mass lost by the core carries only a small, negative energy.\footnote{We note that this can differ considerably depending on the choice of the core size $r_c$.}  The evolution of $E_c$ is therefore determined  mostly by the competition between the first two terms: the conduction out of the core, and the compressional work done on the core by its contracting surroundings.

To relate the evolution of the core energy to that of the mass and velocity dispersion evaluated at $r_c$, we write 
\begin{equation}
E_c=\psi M_c v_c^2 \, ,
\end{equation}
where $\psi$ is a dimensionless parameter characterizing the internal structure of the core. 
For a self-gravitating core in hydrostatic equilibrium, the shape of the normalized velocity dispersion profile $v(r/r_c)/v_c$ uniquely determines the corresponding normalized density profile via Eqs.~\eqref{eq:gravothermal-1} and~\eqref{eq:gravothermal-2}, and hence fixes $\psi$.

Departures from a self-similar evolution can therefore be quantified through
\begin{equation}
    \eta\equiv \frac{{\rm d}\ln\psi}{{\rm d}\ln v_c^2}
 \, ,
 \end{equation}
which vanishes whenever the core retains its self-similar structure. In that case, we have exactly $E_c\propto M_c v_c^2$.

To quantify the mass loss associated with the heating of the
core, we introduce the additional parameter
\begin{equation}
    \hat\zeta \equiv 1+\frac{{\rm d}\ln v_c^2}
    {{\rm d}\ln M_c}
    =\frac{\zeta+\eta}{1+\eta}\,.
\end{equation}
While $\zeta$ relates the evolution of the core mass to that of its energy, $\hat\zeta$ directly relates the mass evolution to the temperature evolution. The two coincide whenever the dimensionless structure of the core is preserved ($\eta=0$). This condition is naturally realized during the self-similar phases of the collapse, in which the density and velocity dispersion profiles retain their shape when expressed in units of the evolving core quantities. Such solutions arise both in the LMFP regime~\cite{Lynden-Bell:1980xip,Balberg:2001qg} and deep in the SMFP regime, as the core becomes thermally decoupled from the surrounding atmosphere. In either self-similar regime, $\zeta$ approaches a constant determined by the energy budget, Eq.~\eqref{eq:core_budget}, yielding
\begin{equation}
    M_c\propto v_c^{-2/(1-\zeta)}\,.
\end{equation}

In App.~\ref{app:self-sim}, we revisit the LMFP self-similar solutions using our prescription for $H$, including the case $\sigma\propto v^{-4}$,\footnote{
A similar result was previously obtained in Ref.~\cite{Outmezguine:2022bhq}.}
and extend the analysis to the SMFP regime for both constant and $\sigma\propto v^{-4}$ cross sections.
We also outline how these results generalize to arbitrary
power-law velocity dependences.

It is useful to understand how $M_c$ and $v_c$ evolve for different values of the $\zeta$ parameter during collapse as this will help us understand the physics of the core evolution in different regimes.

\noindent\textbf{\boldmath$\zeta>1$:} 
Once the instability is triggered $v_c$ can only increase, while $M_c$ only decreases, this mass loss is ultimately demanded by energy conservation, since at fixed or growing mass the energy of the core would grow without bound as the core heats up. For small values of $\eta$ then $\zeta\simeq 1+2\,{\rm d}\ln v_c/{\rm d}\ln M_c<1$. This regime never occurs in our runs during the collapse phase and could only do so for very short-lived phases due to the argument above. It can instead easily occur while the isothermal core is still forming if both the mass and velocity are increasing before the onset of the instability.

\noindent\textbf{\boldmath$0<\zeta<1$:} Conduction outweighs compression and the core loses energy. It can still heat because it sheds mass faster than energy, but this requires more and more mass loss per $e$-fold in $v_c^2$ as $\zeta$ increases, and at $\zeta=1$ the core loses mass without heating at all.

\noindent\textbf{\boldmath$\zeta=0$:} The heat conducted out is replaced by compressional work, $E_c$ stays constant, and the core heats only because a fixed energy is shared by less mass, $M_c\propto v_c^{-2}$. 

\noindent\textbf{\boldmath$\zeta<0$:} Compression outweighs conduction and $E_c$ increases. The resulting energy gain contributes to the heating of the core, reducing the mass loss required for a given increase in temperature. This phase is inherently transient since it requires an external energy supply. Here the specific numerical aspects of our framework are crucial. In fact, a code that does not implement an adaptive grid and has separate conduction and hydrostatic steps cannot properly resolve this regime, and would place the system in an artificial and prolonged $\zeta \to-\infty$ phase with no mass shedding at all, without approaching the final stage of constant-energy mass loss.

\subsection{LMFP cores}
\label{ssec:LMFP_cores}
While $K_n\gg1$, the halo is in the LMFP regime, and the local conduction time of a mass shell is given by~\cite{Balberg:2002ue,Binney2008}
\begin{equation}
 t_{\rm th}=\frac{k_B\rho \,r^{2}}{m\kappa_{\rm LMFP}}\propto\frac{1}{\hat\sigma\,v\,\rho} .
  \label{eq:t_lmfp}
\end{equation}
Clearly, a larger cross section leads to faster heat transfer and core contraction, resulting in an earlier entry into the SMFP regime. If the core remained in the LMFP regime for its entire evolution, the system would collapse to an infinite density
core in a finite time, $t_{\rm collapse}\propto(\hat\sigma \,v_c(t=0)\,\rho_c(t=0))^{-1}$, following a self-similar solution~\cite{Lynden-Bell:1980xip,Balberg:2001qg}.

 In our setup, this self-similar solution has $\zeta=0.784$ and leaves behind an atmosphere with  $\rho\propto r^{-2.1777}$ (see App.~\ref{app:self-sim}). The core mass then evolves as $M_c\propto v_c^{-9.25}$, with significantly more mass loss per $e$-fold increase in velocity than in the constant energy ($\zeta = 0$) case, with $M_c\propto v_c^{-2}$. This can be understood from the structure of Eq.~\eqref{eq:t_lmfp}: at constant cross section the denser and hotter layers at smaller radii nearer to the core  contract faster than the outer layers, so each shell eventually becomes too slow to follow the central contraction, thereby decoupling from the core and remaining as part of the quasi-static atmosphere. The core boundary thus moves inwards in mass (and radius), and it is this progressive thermal decoupling of the outer layers, rather than any direct ejection of particles, that drives the rapid mass loss, while the frozen-in decoupled shells follow the power-law profile set by the atmosphere. We refer to this process as mass shedding.

\subsection{SMFP cores}
\label{ssec:SMFP}
As the core contracts, the inner region reaches the SMFP regime, denoted by $K_n \ll 1$. Here, the local conduction time becomes
\begin{equation}
 t_{\rm th}=\frac{k_B\rho \,r^{2}}{m\kappa_{\rm SMFP}}\propto v\hat\sigma .
\label{eq:t_smfp}
\end{equation}

We also note that, from dimensional arguments, this characteristic time scales as $t_{\rm th}\sim Mv^2/|L|$.
Combining these two expressions, we find that the logarithmic heating rate of the core scales as
\begin{equation}
    \frac{{\rm d}\ln v_c}{{\rm d}t}
    \sim \frac{1}{t_{\rm th}}
    \propto (v_c\hat{\sigma})^{-1}
    \quad\Longrightarrow\quad v_c\propto t\,.
    \label{eq:smfp_heating}
\end{equation}

This regime is therefore characterized by a power-law growth of the central density and temperature, instead of the finite-time runaway behaviour of the LMFP limit. 

Deep in the SMFP regime, our solutions approach the
constant-energy limit defined by $\zeta=0$, yielding
\begin{equation}
M_c\propto v_c^{-2}\propto t^{-2}. 
\end{equation}
This scaling relation plays a central role in this work because it defines the extrapolation we perform in the following, aimed at obtaining the final mass of the GR-unstable core. It is well theoretically justified because it matches exactly the scaling relation obtained from the self-similar solution of App.~\ref{app:self-sim} which the core approaches deep in the SMFP evolution.

We also notice that the core loses substantially less mass per $e$-fold in temperature compared to the LMFP regime. In fact, mass loss occurs primarily at the core boundary, where heat conducted outwards from the interior is absorbed by the outermost layers, causing them to expand into the surrounding LMFP envelope. We refer to this process as \emph{mass evaporation}.

\begin{figure*}[t]
\includegraphics[width=\linewidth]{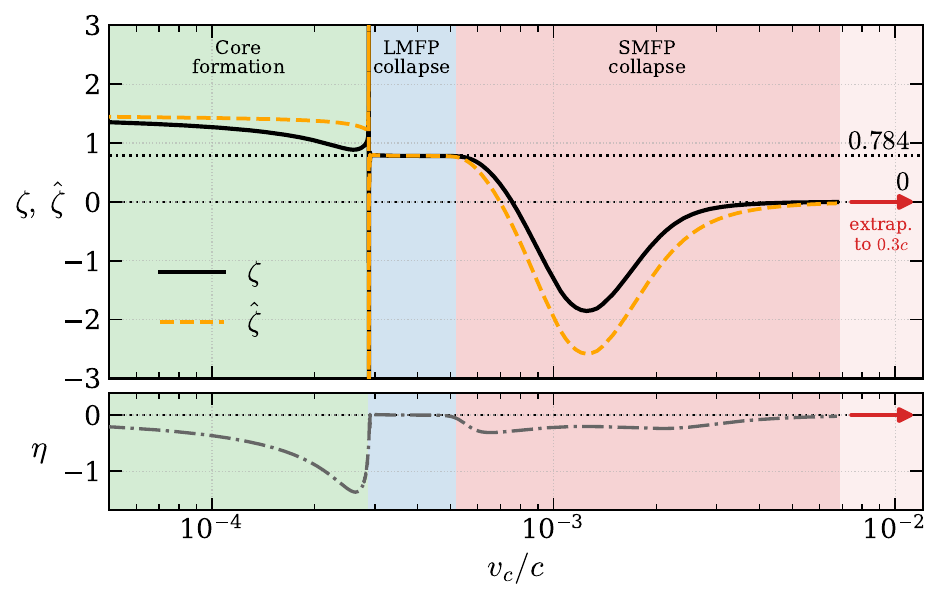}
\caption{\textbf{\boldmath Evolution of the core parameters $\zeta$, $\hat\zeta$ and $\eta$.} Shown as a function of the central velocity dispersion $v_c/c$, for the benchmark halo of Fig.~\ref{fig:grav_ev}, and evaluated within the King radius $r_c$. \textit{Top:} $\zeta$ (solid black) and $\hat\zeta$ (dashed orange). \textit{Bottom:} the structural parameter $\eta$ (dash-dotted grey). The shaded bands mark the three phases of the evolution. Core formation (green) lasts until the central density reaches its minimum. The LMFP collapse (blue) follows. The SMFP collapse (red) begins once the central Knudsen number drops below one, $K_{n,c}<1$. The dotted horizontal lines mark the LMFP and SMFP self-similar values for $\zeta$, $0.784$ and $0$ respectively. Both parameters approach these values in the corresponding phases, and we represent the extrapolation to $0.3\,c$ via the red arrow. Wherever the core structure is preserved ($\eta \simeq 0$) we have $\hat\zeta = \zeta$. }
\label{fig:zeta_ev}
\end{figure*}

\begin{figure*}[t]
    \centering
    \begin{subfigure}[t]{0.48\textwidth}
        \centering
        \includegraphics[width=\linewidth]{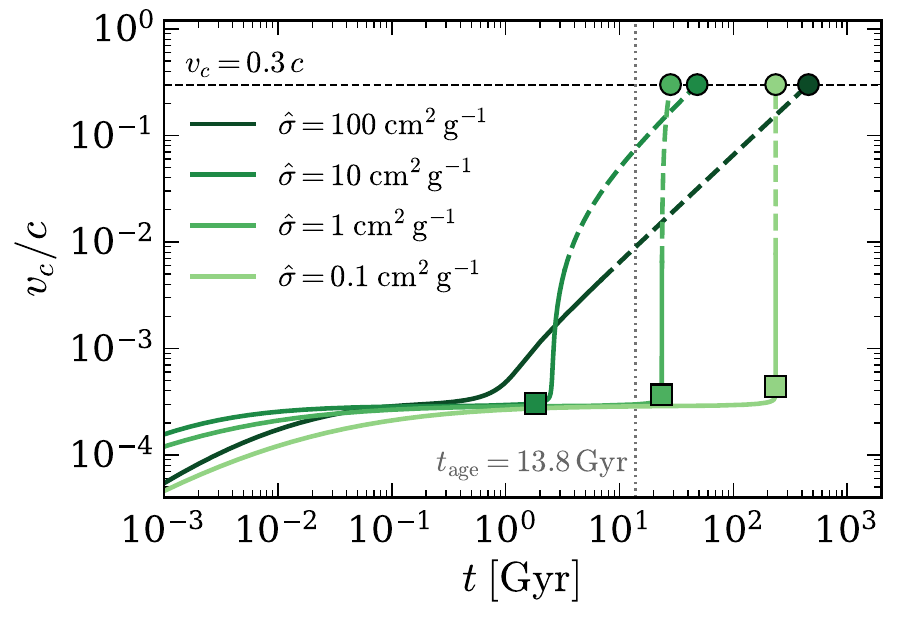}

    \end{subfigure}\hfill
    \begin{subfigure}[t]{0.48\textwidth}
        \centering
        \includegraphics[width=\linewidth]{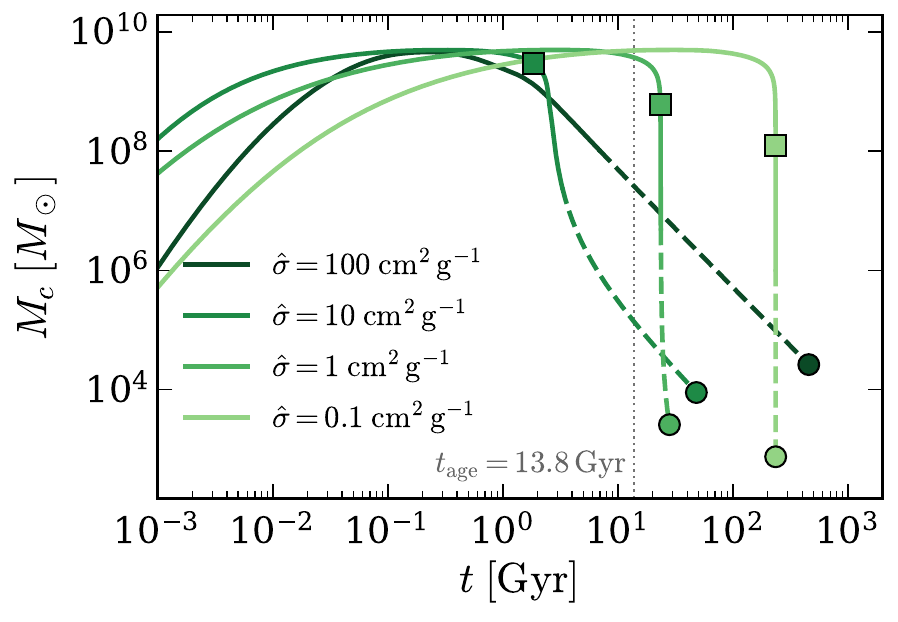}

    \end{subfigure}
    \caption{\textbf{\boldmath Evolution of the central velocity dispersion and core mass for different constant cross sections.} The central velocity dispersion $v_c/c$ (left) and King mass $M_c$ (right) are shown as a function of time, for the benchmark halo of Fig.~\ref{fig:grav_ev}, with $\hat\sigma$ increasing from $0.1$ to $100\,\mathrm{cm^2\,g^{-1}}$ (light to dark green). Solid lines show the numerical evolution, and dashed lines extrapolate it to the onset of the general-relativistic instability, $v_c = 0.3\,c$ (horizontal dashed line, left panel). The vertical dotted line indicates the age of the Universe, $t_{\rm age}$.  Squares mark where the core enters the short-mean-free-path (SMFP) regime, i.e., where the central Knudsen number first drops below ${K_{n,c}} = 1$ after the central density reaches its minimum; for $\hat\sigma = 100\ \mathrm{cm^2\,g^{-1}}$ the core forms directly in the SMFP regime and has no square. Circles mark the onset of the GR instability. 
    }
\label{fig:scan}
\end{figure*}
\subsection{Core evolution and extrapolation}
\label{ssec:core_evolution}

We now use the parameters introduced above to follow the SIDM core through each phase of its evolution, and to motivate our extrapolation to the GR instability. In particular, it is useful to consider the evolution of the $\zeta$, $\hat\zeta$ and $\eta$ parameters defined above to better understand the thermodynamical and dynamical features of each phase. We visualize in Fig.~\ref{fig:zeta_ev} the dependence of these quantities on the central velocity dispersion (which increases monotonically with time), so that the phases of evolution shown in Fig.~\ref{fig:grav_ev} appear in order from left to right.

During the initial core formation, progressively larger parts of the initial NFW cusp thermalize and get incorporated into the core. The shape of the core is approximately preserved ($\eta\simeq0$) and both its mass and energy increase, giving $\zeta\simeq\hat\zeta>1$. As the expanding core approaches the slope change of the NFW profile towards $r_s$, the shape begins to change, and the two parameters separate, as $\eta$ falls to non-zero negative values by the end of this phase.

The transition from core growth to mass loss occurs when $M_c$ reaches its maximum and $\rho_c$ its minimum. Since both $E_c$ and $v_c$ are still increasing at this point, $\zeta$ and $\hat\zeta$ diverge to $+\infty$ as $\dot M_c$ approaches zero from above, and jump to $-\infty$ as $\dot M_c$ changes sign. 

Shortly afterwards $E_c$ reaches its maximum, and subsequently decreases as conductive losses outweigh the other contributions to the core's energy budget. The first part of the collapse occurs in the LMFP regime (highlighted in blue in the figure). In this phase, the core continues to heat up, and its mass decreases significantly. Its structure follows a self-similar solution, and the two parameters converge to the characteristic value $\zeta\simeq\hat\zeta \simeq 0.784$. 

When the core enters the SMFP regime, conductive heat transport becomes diffusion-limited, and energy escapes less efficiently from the dense central region, while the surroundings continue to exert compressional work on it. In this phase, $E_c$ increases and $M_c$ decreases, as reflected by the negative sign of the $\zeta$ parameter. The core changes shape, particularly in its outer layers, implying $\zeta\neq\hat\zeta$. The negative values of $\hat\zeta$ here are associated with reduced mass loss per unit of heating, due to the compressional work of the dense atmosphere on the core, according to $M_c\propto v_c^{-2/(1-\hat\zeta)}$. 

Once the core has contracted and pushed away the leftover dense LMFP atmosphere it becomes isolated and again approaches a self-similar regime. Its subsequent evolution is approximately characterized by a constant heating rate ${\rm d}v_c/{\rm d}t\simeq \mathrm{const}$, and the mass loss becomes $M_c\propto v_c^{-2}$. Once the core is deep in the SMFP and is behaving approximately self-similarly, see App.~\ref{app:self-sim}, we use this asymptotic behavior to extend the numerical solutions all the way to the onset of the GR instability, at $v_c = 0.3c$. For each cross section, we extrapolate from the final state by keeping ${\rm d}v_c/{\rm d}t$ fixed at its endpoint value and setting $\hat\zeta=0$, which is reasonable given that at the end of the runs $\hat\zeta = -\mathcal{O}(0.01)$ and still approaching zero.

The evolution outlined above can be visualized in terms of time evolution of the central velocity and core mass as shown in Fig.~\ref{fig:scan}, for different values of the constant scattering cross section. This plot illustrates how the scattering cross section affects: {\it (i)} the time required to reach GR instability, and, {\it (ii)} the remaining core mass, which are the two relevant quantities under investigation in the context of SMBH formation. 
The left panel shows the central velocity dispersion evolving and finally approaching the threshold $v_c=0.3c$, while the right panel follows the core mass through its initial growth and subsequent decline. Solid curves represent numerical solutions and dashed curves their late-time extrapolations.

For small cross sections, increasing $\hat\sigma$ accelerates the LMFP heat transport, shortening the associated evolution time. It also causes the core to enter the SMFP regime at a less advanced stage of contraction, reducing the substantial mass loss characteristic of LMFP collapse. Since subsequent SMFP evolution involves much less mass loss per logarithmic increase in $v_c$, the core mass at instability increases with $\hat\sigma$. 
However, for  larger cross sections, diffusion through the SMFP core becomes the limiting process since increasing $\hat\sigma$ suppresses conductive transport and delays the approach to GR instability. 

The total evolution time therefore reaches a minimum at an intermediate cross section, whereas the final core mass increases monotonically over the range of cross sections studied. 
This behavior is illustrated in Fig.~\ref{fig:fits}, which shows $t_{\rm GR}$ (upper panel) and $M_{\rm GR}$ (lower panel) as functions of $\hat{\sigma}$.
The characteristic V-shaped dependence of $t_{\rm GR}$ on $\hat{\sigma}$ reflects the competition between the two transport regimes outlined above, and will be a recurring feature throughout this work. In particular, we will investigate below in full detail how baryons and velocity-dependent self-interactions modify the location and depth
of the minimum.

\subsection{Semi-Analytic Model}
\begin{figure}[t]
  \includegraphics[width=\linewidth]{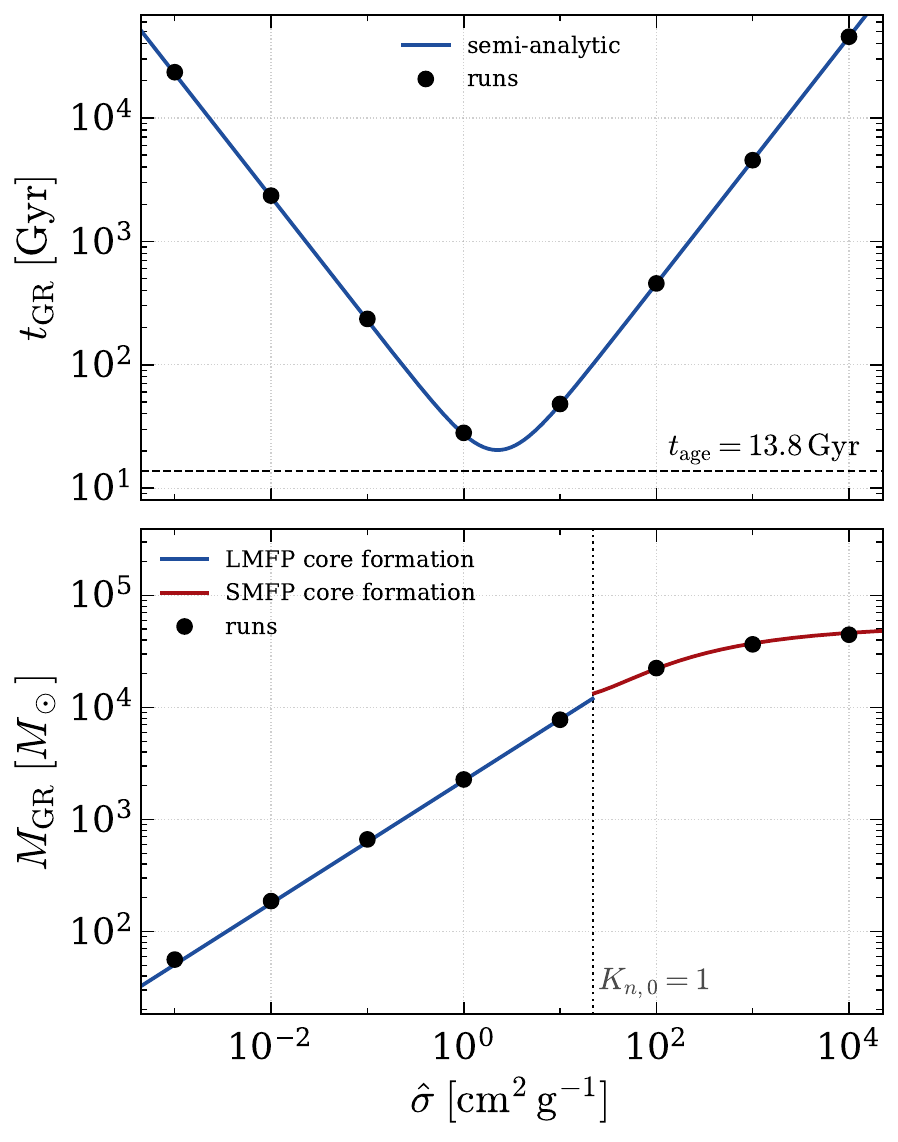}
  \caption{\textbf{\boldmath Semi-analytic expressions against the numerical runs for the benchmark halo, as a function of $\hat\sigma$.} \emph{Top:} time to reach the GR instability, $v_c=0.3 \,c$. Solid line: Eq.~\eqref{eq:tGR}. The horizontal dashed line marks the age of the Universe, $t_{\rm age} = 13.8\,$Gyr~\cite{Planck:2018vyg}. \emph{Bottom:} King mass of the core at the onset of the GR instability. Blue: cores forming in the LMFP regime ($K_{n,0}>1$), Eq.~\eqref{eq:MGR_LMFP}; red: cores forming in the SMFP regime ($K_{n,0}<1$), Eq.~\eqref{eq:MGR_SMFP}; the dotted line marks $K_{n,0}=1$. Points: runs, extrapolated from their final state to $v_c=0.3\,c$.  }
  \label{fig:fits}
\end{figure}

The time taken to reach GR instability, $t_{\rm GR}$, and the mass of the core at this time, $M_{\rm GR}$ can be expressed with universal functions in terms of $\rho_s$, $r_s$ and $\hat\sigma$ only. These semi-analytic expressions arise naturally when we consider the time evolutions of the mass and velocity dispersion in each of the LMFP and SMFP regimes, where:
\begin{itemize}
    \item In the LMFP increasing collisions allow for more heat transfer and a higher cross section speeds up the collapse, such that the same amount of contraction takes a time $\propto \hat \sigma ^{-1}$, while the core sheds mass according to $M_c \propto v_c^{-9.25}$. 

    \item In the SMFP stage, increasing collisions impedes the flow of heat, so a larger cross section slows down the collapse. Here, the time taken goes as $t \propto \hat \sigma $, and the core evaporates mass much more slowly with temperature, with $M_c \propto v_c^{-2}$. 
\end{itemize}

The self-similar solutions derived in App.~\ref{app:self-sim} determine how the properties of the core evolve with time, and thus allow for analytic forms for $t_{\rm GR}$ and $M_{\rm GR}$. In addition, there are short phases in which the core is not self-similar, occurring at the core formation time, and the transition between the LMFP and SMFP regimes. These phases must be included in the semi-analytic expressions and can be calibrated using our numerical runs. The full derivation of these expressions is shown in App.~\ref{app:semi_analytic}.

In Fig.~\ref{fig:fits}, top panel, we show a comparison of the semi-analytic expressions, Eq.~\eqref{eq:tGR}, with the time at which each of our runs reaches $v_c=0.3c$, assuming our benchmark halo scenario and using the extrapolation described in Sec.~\ref{ssec:core_evolution} for when the run has stalled, over seven decades in cross section. The collapse time is set by the LMFP term ($\propto\hat\sigma^{-1}$) at small cross sections and by the SMFP term ($\propto\hat\sigma$) at large ones. It reaches a minimum of $t_{\rm GR}\simeq20$~Gyr at $\sigma/m\simeq2\,{\rm cm^2\,g^{-1}}$, where the two phases take comparable times. This behavior matches the simulation-based results reported by Ref.~\cite{Gurian:2026tcr} in their Fig.~3. 

Notably, for this halo the GR instability is therefore never reached within the age of the universe (dashed line) for any constant cross section. In Fig.~\ref{fig:fits}, bottom panel, we show the corresponding King mass at the onset of the GR instability. For cores that form in the LMFP regime (blue), which correspond to $\hat\sigma\lesssim22\,{\rm cm^2\,g^{-1}}$ for our benchmark halo, we can clearly see the power-law behavior $M_{\rm GR}\propto\hat\sigma^{0.55}$, which  follows from the LMFP and SMFP self-similar scalings (Eq.~\ref{eq:MGR_LMFP}). For cores that form in the SMFP regime (red), the LMFP mass loss is absent, and the growth of $M_{\rm GR}$ is due to extra compression in the initial phase of collapse due to the interaction with the outer halo region that is in the SMFP regime (Eq.~\ref{eq:MGR_SMFP}). We empirically find that this increase scales with the square root of the gravitational self-energy of the SMFP region of the NFW halo. Since the whole NFW halo has finite energy, our fit for $M_{\rm GR}$ flattens at large cross sections. To distinguish between cores that form in the LMFP and SMFP regimes, we use the Knudsen number of the core at formation, $K_{n,0}=\sqrt{4\pi G}/(\hat\sigma\rho_{c,0}^{1/2}v_{c,0})\simeq2.19/(\hat\sigma\rho_s r_s)$, with $K_{n,0}=1$ shown as a vertical dotted line in Fig.~\ref{fig:fits}. Here $v_{c,0}\simeq0.2974\,v_s$ and $\rho_{c,0}\simeq2.36\,\rho_s$ are the velocity dispersion and density at core formation, respectively, and $v_s \equiv r_s\sqrt{4\pi G\rho_s}$ is the scale velocity of the halo. The mass in the whole SMFP region at the onset of the GR instability can be obtained by multiplying $M_{\rm GR}$ by a fixed factor of 3.61 as described in App.~\ref{app:semi_analytic}.

Although we show results for our benchmark halo, the code works in units of $\rho_s$ and $r_s$, so that each run can be rescaled to any NFW halo with the same $\hat\sigma\rho_s r_s$ (see App.~\ref{app:code_units}).
Likewise, Eqs.~\eqref{eq:tGR}, \eqref{eq:MGR_LMFP} and~\eqref{eq:MGR_SMFP} depend only on $\rho_s$, $r_s$ and $\hat\sigma$, and the result shown in Fig.~\ref{fig:fits} can be translated to any NFW halo. Neglecting the short transition phase, Eq.~\eqref{eq:tGR} gives a universal minimum time 
\begin{equation}
    t_{\min}\approx 58\,\frac{r_s}{v_s}\left(\frac{c}{v_s}\right)^{1/2},
\end{equation}
at $\hat\sigma\approx {7.2}\,{(\rho_s r_s)^{-1}}\sqrt{{v_s}/{c}}\,$.

General-relativistic corrections enter at relative order $(v_c/c)^2$ and become important only as the core approaches the relativistic instability~\cite{Feng:2021rst}. For halo evolutions that are dominated by the time spent in SMFP the core spends $\sim66\%$ of its evolution between $v_c=0.1c$ and $0.3c$, the error should then be around $\mathcal{O}(10\%)$. Since relativistic gravity is stronger than its Newtonian counterpart, we expect it to accelerate the final contraction, so that our Newtonian treatment slightly overestimates the time to the GR instability.

In summary, for our benchmark halo, there is no constant cross section that reaches the GR instability within the age of the Universe. Increasing $\hat \sigma $ shortens the LMFP phase but increases the time spent in the SMFP phase, so that the collapse time has a minimum of $t_{\rm GR}\simeq20$~Gyr
at $\hat\sigma\simeq2\,{\rm cm^2\,g^{-1}}$. Further decreasing the time of collapse requires speeding up the evolution. Baryons can do so by deepening the central potential, which we study in Sec.~\ref{sec:baryons}, while velocity-dependent cross sections can significantly speed up the SMFP evolution, which we discuss in Sec.~\ref{sec:vdcs}.

\section{The role of baryons}
\label{sec:baryons}
\begin{figure*}[t]
\includegraphics[width=\linewidth]{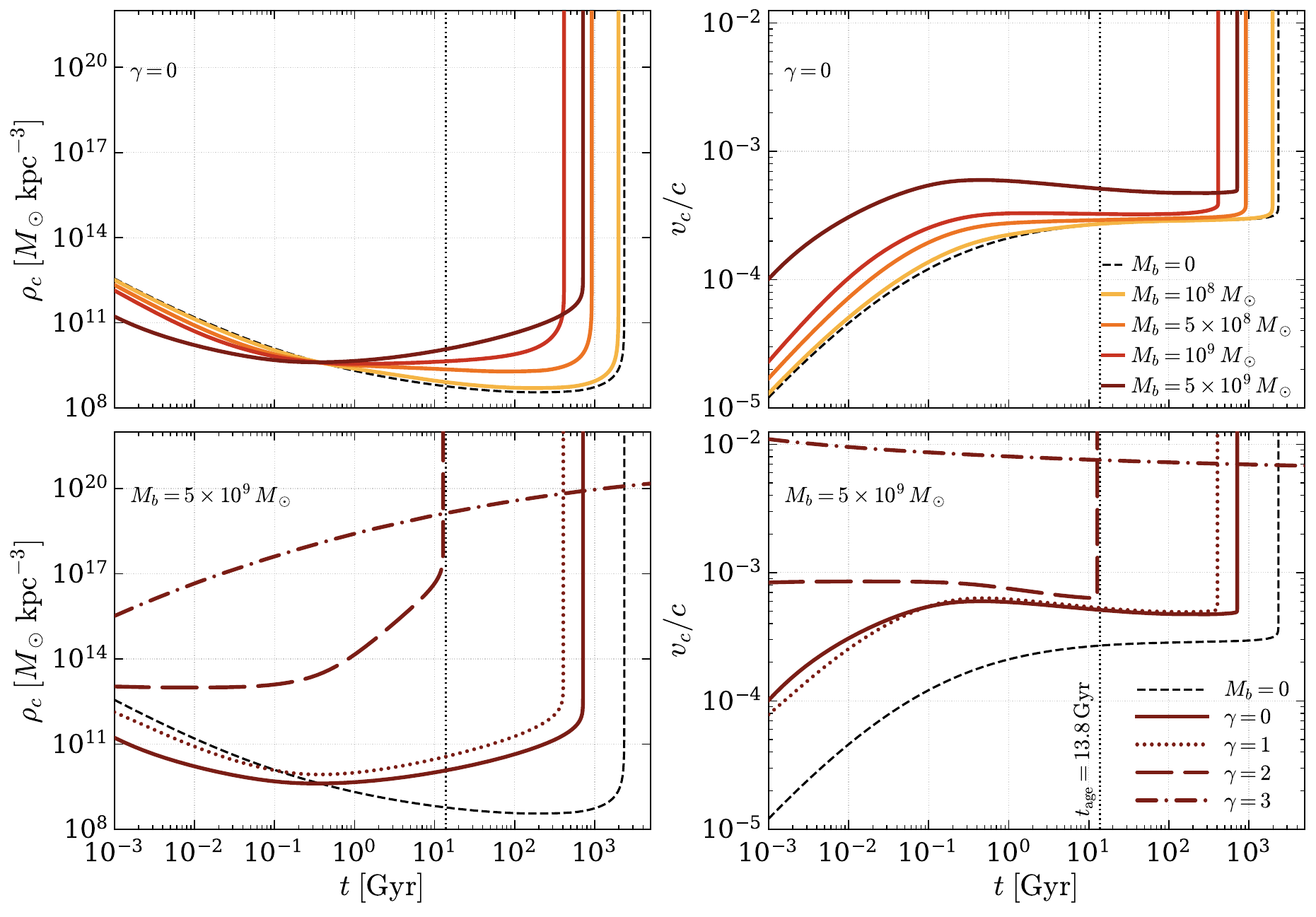}
\caption{\textbf{\boldmath Effect of baryons on the evolution of the central SIDM density and velocity dispersion.} The central density $\rho_c$ (left) and central velocity dispersion $v_c/c$ (right) are shown as a function of time, for the benchmark halo with $\hat\sigma=0.01\,\mathrm{cm^2\,g^{-1}}$, in the presence of regularized power-law baryonic profiles $\rho_b\propto r^{-\gamma}$, Eq.~\eqref{eq:Mb_powerlaw_cored}, with $R_b=0.1\,r_s$ and $R_c=10^{-5}\,r_s$. \textit{Top:} $\gamma=0$ for different baryonic masses $M_b$. \textit{Bottom:}  $M_b=5\times10^{9}\,M_\odot$ for different slopes $\gamma$. The dashed black line is the baryon-free case ($M_b=0$), and the vertical dotted line marks the age of the Universe, $t_{\rm age}=13.8$~Gyr.  }
\label{fig:vc_vs_t_baryons}
\end{figure*}

Following Refs.~\cite{Feng:2020kxv,Zhong:2023yzk,Feng:2025rzf} we model baryons as a static spherically symmetric external density profile that does not respond to the evolution of the SIDM profile.  Whenever baryons are included the definition of the enclosed mass becomes 
\begin{equation}
    M_{\rm tot}(r)=M(r)+M_b(r) \, ,
    \label{eq:mtot}
\end{equation}
where $M$ and $M_b$ are the enclosed dark matter and baryonic mass, respectively. In our setup the redefinition, $M\rightarrow M_{\rm tot}$ in Eqs.~\eqref{eq:gravothermal-2} and \eqref{eq:scale_height_total_mass} then captures the full effect of the baryons on the gravothermal evolution of SIDM since the only influence of the baryons on the SIDM evolution is through the enclosed mass. We keep the notation $\rho$ and $v$ to refer exclusively to the DM properties, using the subscript $b$ whenever we instead refer to the baryonic properties.

We consider a class of regularized power-law profiles with a cored region below radius $R_c$ and a cutoff above radius $R_b$ with a density slope $\rho_b\propto r^{-\gamma}$ in between the two radii. The profiles are then given by
\begin{equation}
  \rho_b(r) =
  \begin{cases}
    \rho_{b,c} & r < R_c,\\[3ex]
    \rho_{b,c}\;\left(\frac{r}{R_c}\right)^{-\gamma}, & R_c \le r < R_b,\\[3ex]
    0, & r \ge R_b,
  \end{cases}
  \label{eq:Mb_powerlaw_cored}
\end{equation}
where we fix $\rho_{b,c}$ for each profile so as to have a total baryonic mass $M_b(R_b) \equiv M_b$. Through this section we define $R_b=0.1 \,r_s$ and $R_c=10^{-5} \,r_s$. The qualitative results, however, remain valid for all profiles with $R_c\ll R_b$ and $R_b$ taken to be within a few orders of magnitude of $r_s$.

We find the following three effects of baryons in the different stages of the evolution of the system.

\emph{ Initial conditions.} At the beginning of the evolution, we initialize by enforcing hydrostatic equilibrium, so the additional gravitational pull of the baryons raises the velocity dispersion required for hydrostatic support. This effect slows down the initial evolution of the SIDM halo because more thermal energy needs to be redistributed. However, this effect is always subdominant with respect to the following two points.

\emph{ Core formation.} Heat exchange drives the formation of an isothermal core, as in the baryon-free case. The baryons deepen the potential well, so the isothermal core that forms is smaller, denser and hotter. This speeds up the subsequent evolution of the core: in the LMFP regime by shortening its conduction time, and in the SMFP regime by starting the core further along its evolution, closer to the GR instability.

\emph{ Delay/halt of collapse.} The baryonic potential alters the specific heat capacity of the inner region, and, in some circumstances, can  remove the instability, stalling the collapse.

The first two effects have been discussed previously (see, e.g., Refs.~\cite{Feng:2020kxv,Zhong:2023yzk,Feng:2025rzf}). To our knowledge, the third has not been discussed in the context of SIDM; an analogous effect has, however, been previously studied for star clusters in a fixed Plummer potential~\cite{Yoon_2011}.

In the following subsections we first demonstrate these three effects within our formalism, and then explain the stalling effect in terms of the virial theorem in the presence of an external gravitational potential. 

\subsection{Core Evolution in a Baryonic Potential}

\begin{figure*}[t]
\includegraphics[width=\linewidth]{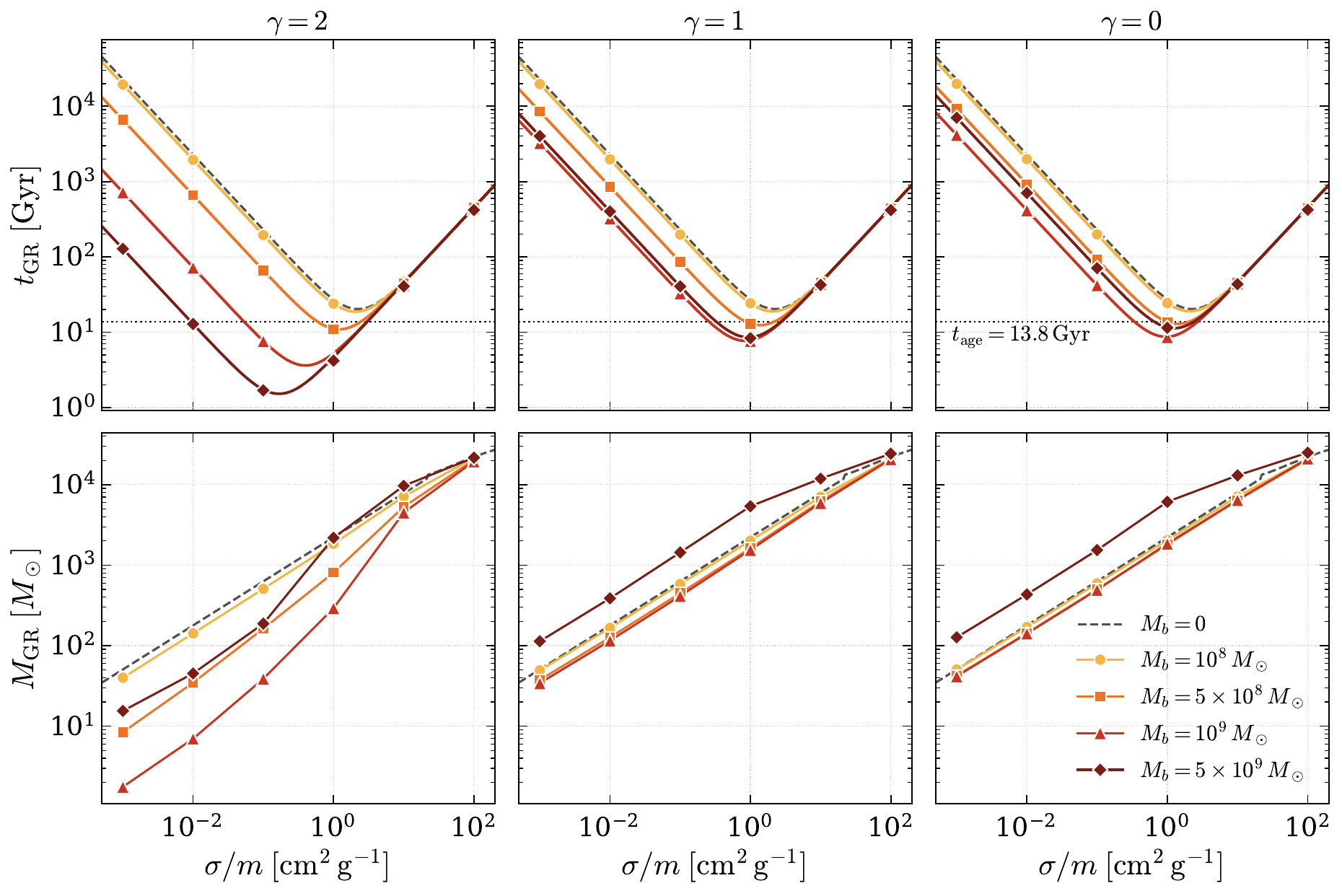}
\caption{\textbf{\boldmath Time and core mass at the GR instability with baryons.} Time $t_{\rm GR}$ (top) and core mass $M_{\rm GR}$ (bottom) at the onset of the GR instability, $v_c=0.3\,c$, are shown as a function of $\hat\sigma$, for the benchmark halo with regularized power-law baryonic profiles ($R_b=0.1\,r_s$, $R_c=10^{-5}\,r_s$). Columns show $\gamma=2$, $1$ and $0$ (left to right); colours and markers indicate the baryonic mass $M_b$. Markers are the runs, extrapolated from their final state to $v_c=0.3\,c$. Solid lines show our semi-analytic fit in the top panels and connect the runs in the bottom panels. The dashed grey lines are the baryon-free ($M_b=0$) models for $t_{\rm GR}$ and $M_{\rm GR}$, and the horizontal dotted line marks $t_{\rm age}=13.8$~Gyr.}
\label{fig:tGR_vs_sigma_baryons}
\end{figure*}
Here, we demonstrate the interplay of these three effects by applying our gravothermal framework to the benchmark halo with varying baryonic potentials and cross sections. The main findings are visualized in Fig.~\ref{fig:vc_vs_t_baryons}.

The figure illustrates the time evolution of the central density (left panels) and velocity dispersion (right panels) for both the mass and the profile shape and for a constant cross section $\hat\sigma=0.01\,$cm$^2$/g. 
The {top panels} of Fig.~\ref{fig:vc_vs_t_baryons} show the time evolution for a flat baryonic profile ($\gamma=0$) while we vary the total baryon mass, and illustrate the following two competing effects at fixed $\gamma=0$:
\begin{itemize}
    \item  Increasing the baryonic mass $M_b$ raises the initial velocity dispersion and leads to a denser isothermal core, accelerating conduction. 
    \item  If the baryonic mass becomes too large and dominates the inner region, $v_c$ peaks and then decreases, delaying the onset of runaway heating. This is demonstrated in the  non-monotonic behavior of the time to collapse for increasing baryonic masses, as shown in the top panels of Fig.~\ref{fig:vc_vs_t_baryons}.
\end{itemize}

The {bottom panel} of Fig.~\ref{fig:vc_vs_t_baryons} shows the same time dependence for different values of the slope $\gamma$ for a fixed baryonic mass component, $M_b=5\times10^9\,M_\odot$, and exhibits the following behavior:
\begin{itemize}
\item For $\gamma\leq2$, the evolution is qualitatively similar, with the core being slowed down by a stalled cooling phase before entering an accelerated collapse due to the higher central density and temperature once the instability triggers, resulting in an acceleration to the final collapse. Here steeper baryon profiles lead to denser, hotter cores and shorter stalling, such that the collapse speeds up for higher values of $\gamma$.
\item The trend reverses for $\gamma\geq3$. Here the baryons still dominate the enclosed mass after the isothermal core has formed. Since the DM core never becomes self-gravitating, $v_c$ keeps decreasing without any collapse, even on timescales longer than the baryon-free collapse time.
\end{itemize}
The collapse time is therefore a non-monotonic function of both $M_b$ and $\gamma$. 

To summarize, Fig.~\ref{fig:vc_vs_t_baryons} shows that concentrating the baryons towards the center of the halo (both for the normalization and steepness of the density profile) speeds up the collapse only so long as the DM potential can still dominate the inner part of the core during the collapse phase.

In Fig.~\ref{fig:tGR_vs_sigma_baryons} we show how baryons affect the time to reach the GR instability, $t_{\rm GR}$, and the core mass at that point, $M_{\rm GR}$, where we extrapolate the results by using the fact that the core has become approximately self-gravitating when the runs become too slow to evolve, so that we can use the same method as in Sec.~\ref{sec:constant}. The top panels show $t_{\rm GR}$, as a function of cross section for our benchmark halo. From left to right the baryonic profiles become progressively shallower ($\gamma=2,1,0$), and colors indicate the baryonic mass. The dashed line shows the baryon-free case and the dotted line the age of the Universe. We show both the results of our runs (symbols) and the semi-analytic fit of App.~\ref{app:semi_analytic} (solid lines). The $\gamma\geq3$ profiles are not shown, as they do not collapse in our runs, but the final time at the end of those runs tells us they would take a time at least longer than the baryon-free case. As before, $t_{\rm GR}$ is extrapolated to $v_c=0.3\,c$ once the core is deep in the self-gravitating SMFP regime.

{\it We find that baryons accelerate the collapse, especially for $\gamma\sim2$ and small cross sections.} For $\gamma=2$ and $M_b=5\times10^9\,M_\odot$, the minimum $t_{\rm GR}$ shifts from $\sigma/m\simeq2\,\mathrm{cm^2\,g^{-1}}$ in the baryon-free case to $\sim0.2\,\mathrm{cm^2\,g^{-1}}$, and falls from $\sim20$ to $\sim1.5$~Gyr. At large cross sections, all curves converge to the DM-only prediction. In fact, in that regime most of the time to reach GR instability is spent deep in the SMFP regime, where the core is already self-gravitating and evolves almost independently of the external potential, so a speedup in the initial phases of collapse has minimal effect on $t_{\rm GR}$. 

The bottom panels of Fig.~\ref{fig:tGR_vs_sigma_baryons} show the core mass at the GR instability, $M_{\rm GR}$, as a function of the cross section, for each baryonic profile. Symbols show the results of our runs, extrapolated to $v_c=0.3\,c$ as before, and solid lines connect them. The dashed line shows the semi-analytic prediction without baryons. 
For shallow profiles, $M_{\rm GR}$ differs from the baryon-free value by less than a factor of 3, even for the highest baryon masses explored. For steep $\gamma\sim2$ profiles and small cross sections, $M_{\rm GR}$ is up to a factor of order 10 smaller when compared to the baryon-free evolution. We find that, for halos that reach deep into the SMFP regime, the self-similar prediction that the SMFP region is 3.61 times the $M_{c}$ holds up to $\mathcal{O}(10\%)$ corrections; it seems likely that as the core settles in even deeper in the self-gravitating region this relation will only become more precise.

\subsection{Heat capacity and the stalling of gravothermal collapse}
\label{sec:baryon_stalling}

Here, we provide a more rigorous mathematical framework to demonstrate under which conditions the stalling effect actually happens, and discuss more key aspects of this phenomenon.
To do so, let us introduce first the moment of inertia of the SIDM component,
$I=4\pi\int_0^R \rho(r)\,r^4\,dr$~\cite{Clausius01081870}, and assume approximate virial equilibrium and negligible surface 
pressure.  
We thus obtain
\begin{equation}
\begin{aligned}
\tfrac12\ddot I
&=4\pi\int_0^R \rho(r)
\left[3rv^2-GM(r)-GM_b(r)\right]r\,dr \, ,\\
&=2\mathcal K+U_{\rm self}+\mathcal W_{\rm ext}
\simeq 0\,,
\end{aligned}
\end{equation}
where $\mathcal K$ and $U_{\rm self}<0$ are the kinetic and  gravitational self-energies of the SIDM component, respectively, and $\mathcal W_{\rm ext}=-\int r\,\partial_r\Phi_b\,dM$  is the virial contribution of the external baryonic potential. 

For a power-law baryonic density profile  $\rho_b\propto r^{-\gamma}$, with $0\leq\gamma<3$ and $\gamma\neq2$, the potential scales as $\Phi_b\propto r^{-s}$, up to an additive constant, with $s=\min(\gamma,3)-2\le1$ and the special case $\Phi_b\propto\ln r$ for $\gamma=2$. For $\gamma>3$ the enclosed mass is dominated by the core and the potential is simply Keplerian. Choosing the zero of the potential so that $\Phi_b\propto r^{-s}$ holds exactly, we have $\mathcal W_{\rm ext}=sU_{\rm ext}$, where $U_{\rm ext}=\int\Phi_b\,dM$. In the regime where the external potential dominates and $|U_{\rm ext}|\gg |U_{\rm self}|$ the specific heat becomes
\begin{equation}
 C\equiv\frac{dE}{dT}
 =\frac{3}{2}Nk_B\,\frac{s-2}{s} \, ,
\end{equation}
and the sign of the heat capacity therefore depends on the slope of the baryonic density profile. 
For $\gamma<2$, the heat capacity is positive and the core cools as it loses energy, suppressing the feedback responsible for gravothermal collapse. 
On the other hand, for $\gamma>2$, the heat capacity is negative and the feedback 
can persist even when baryons dominate the gravitational field. 

Importantly, for any realistic and physically stable configuration, the central baryons should have a finite central temperature and density core, irrespective of their outer slope, which justifies our parametrization of Eq.~\eqref{eq:Mb_powerlaw_cored} and makes our result and discussion in this section general to most physical configurations. Within this core, the heat capacity is positive, so the central region of a SIDM halo dominated by the baryonic potential always has an effective positive heat capacity.\footnote{This argument does not apply if a central black hole dominates the potential, which is then approximately Keplerian.}
In fact, as we show in App.~\ref{app:stability}, whenever a finite external potential dominates over the SIDM self-gravity there is always a stable isothermal solution and the gravothermal catastrophe is avoided.

The inner SIDM then settles into a stable, near-isothermal profile in the baryonic potential, whose normalization and temperature are set by the amount of DM that has had time to interact and thermalize. Because this equilibrium is stable, the collapse stalls. It can restart only if this equilibrium itself changes, for example if more DM from the outer halo is thermalized into the core, the inner DM could become self-gravitating again. If no further DM can be supplied, the baryon-supported core is a stable end state and the collapse will never restart. 
As a consequence, there is an optimal baryon mass and slope, which corresponds to the best balance between maximizing the acceleration of the core formation while minimizing the time spent in a stalled metastable state.

In the case of our regularized power-law profile slopes, we find that if we only consider baryonic profiles that have masses below the cosmic baryon fraction, $M_b/M_{200}\leq \Omega_{\rm b}/\Omega_{\rm m}\approx0.157$~\cite{Planck:2018vyg}, the range $\gamma\in[2,2.5]$ is optimal to allow for the fastest collapse. This is because these profiles allow the highest amount of baryon mass to be packed into the halo before the stalling occurs. For these profiles increasing the baryon mass speeds up the collapse up to masses above the cosmic baryon fraction, so within the physically allowed range more baryon mass only shortens the collapse time. This is because they offer the best mix of components, a power-law tail that has local negative heat capacity and a small mass in the inner cored region. Shallower profiles have positive heat capacity throughout the whole baryon profile and hence are limited in how effectively they can channel SIDM mass inward without causing a long stalling phase. Steeper profiles instead end up with overly dense cores which inevitably stall the collapse for large periods of time once the SIDM thermalizes at its center. Once the SIDM dominates its own core, however, the baryons no longer affect its evolution, and the core tends towards the same self-similar SMFP solution as in the baryon-free case, which justifies extrapolating our runs to the GR instability using the same method described in Sec.~\ref{sec:constant}.

In Fig.~\ref{fig:vc_vs_t_baryons} this explains the late-time decrease in $v_c$ for the most massive baryonic profiles. For $\gamma=0,1$ and $M_b=5\times10^9\,M_\odot$, the baryons dominate the inner region, so the core has a positive heat capacity and cools as it thermalizes with the colder outer regions of the halo. The steeper $\gamma=2$ profile funnels the SIDM into a smaller and denser region, which contracts more as it cools than for the shallower profiles, consistent with the nearly marginal heat capacity of a baryon-dominated $\rho_b\propto r^{-2}$ region. Its density therefore catches up with that of the enclosed baryons much faster, so that the SIDM rapidly exits the stalled phase with a much shorter conduction time. For $\gamma=3$, the cored region contains a much larger fraction of the baryonic mass than for shallower profiles, and even the more efficient funneling of the SIDM does not allow it to quickly dominate the inner region. The core therefore remains stalled close to a stable equilibrium, and can only resume its collapse once enough mass from the halo has thermalized for the central DM density to become comparable to that of the baryons. Steeper profiles effectively behave as $\gamma=3$ since the potential outside the cored region is approximately Keplerian and the density of the inner core only changes at most by a factor of order 10 at fixed mass.

The same competition shapes the top panels of Fig.~\ref{fig:tGR_vs_sigma_baryons}. For $\gamma=0,1$ increasing the baryonic mass from $10^9$ to $5\times10^9\,M_\odot$ lengthens $t_{\rm GR}$, because the longer stalling outweighs the faster core formation, while for $\gamma=2$ the collapse time decreases with $M_b$ over the whole range shown. Baryons also determine the profile of the central DM when it becomes self-gravitating, if the SIDM has undergone a meta-stable stalled phase it will be distributed in an isothermal core whose mass and temperature are set by the baryon potential, with steeper profiles leading to denser, hotter but less massive cores. Moreover a core that starts collapsing from an isothermal shape can gain extra binding energy while relaxing to the self-similar profile depending on how the shape of the baryons has redistributed the mass around the inner core region. The combination of these effects can be seen in the bottom panels of Fig.~\ref{fig:tGR_vs_sigma_baryons}. 

As a final remark we note that, while in all the baryon runs that collapse the core appears to settle into the self-similar solution, with $\hat\zeta$ steadily approaching zero from below, we cannot follow all runs as deep into the collapse, and the extrapolation starts from $\hat\zeta\sim-0.1$ for most runs and from $\hat\zeta\sim-0.5$ for the steepest and most massive profiles. As a result, we may be underestimating both $t_{\rm GR}$ by $\lesssim10\%$ and $M_{\rm GR}$ by up to a factor of a few (assuming $\hat\zeta$ relaxes as in the runs we could evolve further).

\section{Velocity-dependent cross sections}
\label{sec:vdcs}

\begin{figure*}[t]
    \centering
    \includegraphics[width=\linewidth]{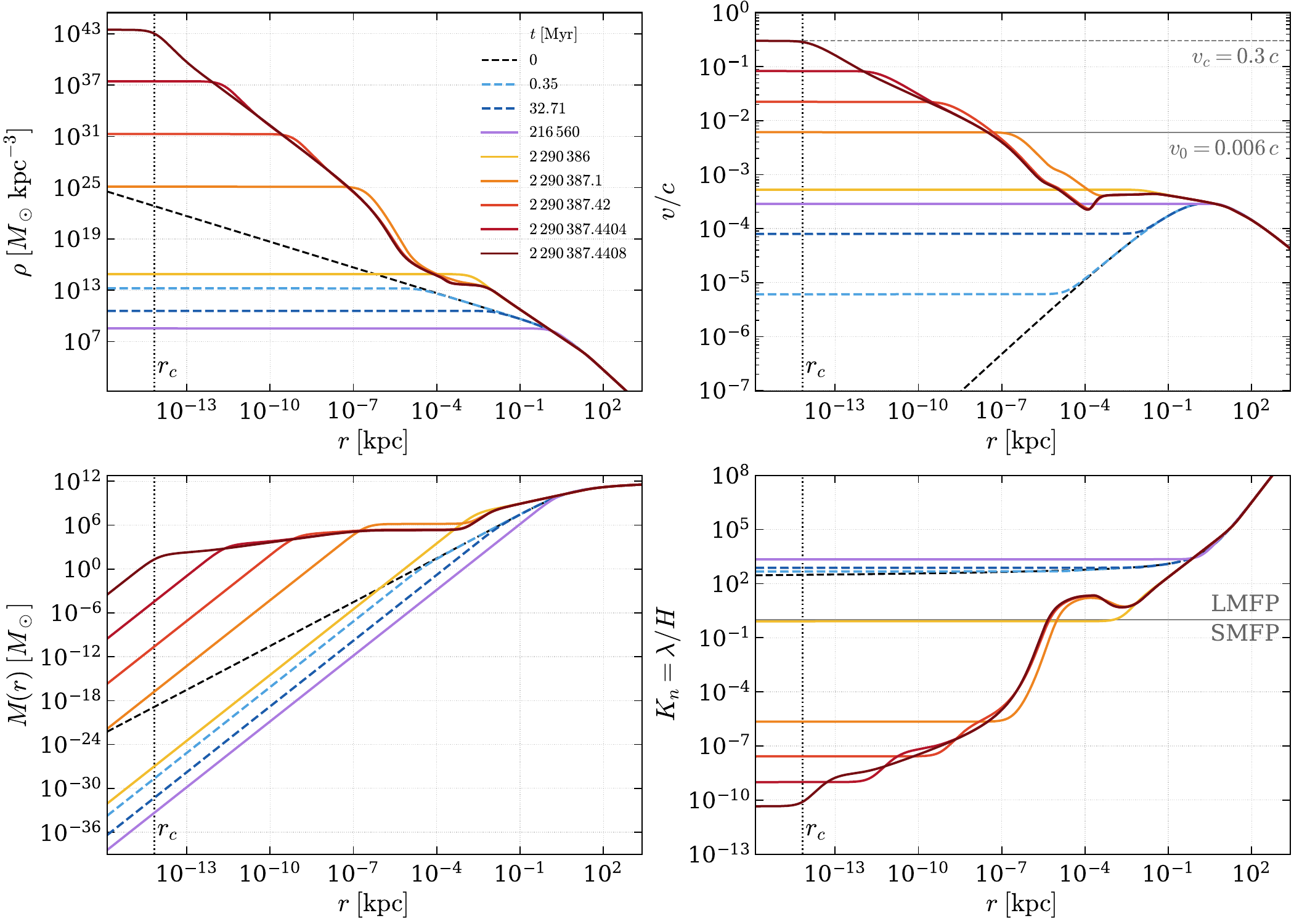}
\caption{\textbf{\boldmath Gravothermal evolution of the benchmark halo with a velocity-dependent cross section.}
The cross section follows Eq.~\eqref{eq:sigma_v}, with $\hat\sigma_0=0.01\,\mathrm{cm^2\,g^{-1}}$ and $v_0=6\times10^{-3}c$. Panels, colors and line styles are as in Fig.~\ref{fig:grav_ev}; in the top-right panel, the horizontal grey lines mark $v=v_0$ (solid) and $v=0.3\,c$ (dashed). Since $v_c\ll v_0$ until late times, the evolution closely follows the constant cross section case: the core forms in the LMFP regime, reaches its minimum central density at $t\simeq2.2\times10^{5}$\,Myr, and enters the SMFP regime at $v_c\simeq5.3\times10^{-4}c$, only $\simeq1.4$\,Myr before the onset of the GR instability at $t_{\rm GR}\simeq2.29\times10^{6}$\,Myr. As in Fig.~\ref{fig:grav_ev}, there is a late-time bump in $K_n$ at $r\sim10^{-4}$~kpc, with a corresponding dip in $v$; see that caption for the explanation.}
\label{fig:grav_ev_vel_dependent}
\end{figure*}

While our code is able to accommodate many different velocity dependences of the cross section, for the purpose of this paper we focus on the phenomenological form
\begin{equation}
\hat\sigma(v)=\frac{\hat\sigma_0}{\left[1+(v/v_0)^2\right]^2}\, ,
 \label{eq:sigma_v}
\end{equation}
where $\hat\sigma_0$ is the cross section per unit mass in the low-velocity limit, and $v_0$ is the velocity scale above which the cross section falls off as $v^{-4}$. Equation~\eqref{eq:sigma_v} is an effective cross section, averaged over scattering angles and over a local Maxwellian velocity distribution. We choose this form because it roughly reproduces the low- and high-velocity behavior of the thermally averaged Born cross section expected from scattering through a light mediator~\cite{Feng:2009hw,Buckley:2009in,Tulin:2013teo,Outmezguine:2022bhq,Gad-Nasr:2023gvf}. The velocity dependence enters only through the conductivity, so each shell conducts with a cross section set by its local temperature, and the local conduction times follow from the substitution $\hat\sigma \to \hat\sigma(v)$ in Eqs.~\eqref{eq:t_lmfp} and~\eqref{eq:t_smfp}. The key difference is that, for $v \gg v_0$, the conductivity is suppressed by a factor $\hat\sigma(v)/\hat\sigma_0 \propto v^{-4}$ in the LMFP and enhanced by a factor $\hat\sigma_0/\hat\sigma(v) \propto v^{4}$ in the SMFP, relative to a constant cross section. Since the cross section decreases as the core heats, the velocity dependence slows down the LMFP phase and speeds up the SMFP one when compared to a constant $\sigma=\sigma_0$.

In the SMFP, cores with $\hat\sigma\propto v^{-4}$ evolve towards self-similar solutions that are not compact like the ones from constant cross sections and instead have power-law tails $\rho\propto r^{-2.455}$ (see App.~\ref{app:self-sim} for more details). As a result, for small enough choices of $v_0$ and $\sigma_0$ the solver is able to reach all the way to $v=0.3 \,c$ and no extrapolation is needed. Our main findings are:
\begin{itemize}
\item Velocity-dependent cross sections can make the collapse significantly faster than in the constant cross section case. The fastest time to GR instability is approximately 24 times faster than the fastest constant cross section collapse. The gain is largest for $v_0\lesssim v_{c,0}$ and requires a value of $\sigma_0$ for which the core enters the SMFP regime as soon as it forms, $v_t \sim v_{c,0}$.

\item The final core is lighter. Once $v \gg v_0$, the core sheds mass faster in the SMFP than for a constant cross section, with $M_c \propto v_c^{-2.39}$ compared to $M_c \propto v_c^{-2}$. Moreover, at fixed $\sigma_0$, a lower $v_0$ makes the core enter the SMFP later, so it loses more mass due to the intense mass shedding of the LMFP regime. For $v_0\lesssim v_{c,0}$, the value of $\sigma_0$ that minimizes the time to collapse gives a core an order of magnitude less massive at collapse than the quickest constant cross section core, while the maximum core mass at collapse is $\sim 50$ times smaller, based on our extrapolations to higher $\sigma_0$.

\item The mass in the SMFP at collapse is increased by many orders of magnitude. Unlike in the constant cross section SMFP where the outer regions are coupled to the evolution of the central core because it evolves more slowly than its atmosphere, for steep velocity dependences ($\sigma\propto v^{-a}$ and $a>1$) the inner regions evolve faster. Therefore, once the SMFP core enters the $v^{-4}$ regime, the SMFP envelope remains frozen and nearly constant all the way to collapse.
\end{itemize}
In Fig.~\ref{fig:grav_ev_vel_dependent} we show the evolution of the SIDM halo for a velocity-dependent cross section with $\hat\sigma_0 = 0.01\,$cm$^2$/g and $v_0 = 0.006c$. While $v < v_0$, the evolution follows the  constant cross section case described in Fig.~\ref{fig:grav_ev}, where a constant density core forms, which then collapses in the LMFP regime, and enters the SMFP regime when $v_c \simeq 5 \times 10^{-4} c$. At this point, there is a period in the SMFP that follows the same behavior as in the constant cross section case, where the conduction is diffusion-limited. Then, once $v_c \gtrsim v_0$, the behavior changes. The SMFP conduction time given by Eq.~\eqref{eq:t_smfp} then follows the scaling $t_{\rm th} \propto v {\hat \sigma} \propto v^{-3}$. That is, as the core heats, the mean free path decreases more slowly than it would for constant cross sections and the conductivity increases, so the core loses heat faster and faster. Following the same argument as in Eq.~\eqref{eq:smfp_heating}, we find that the previously computed linear growth of $v_c \propto  t$ for $v_c \ll v_0$, becomes $d v_c /dt \propto v_c^4$ at $v_c \gg v_0$, making the time to reach the GR instability much shorter. Because the core now evolves faster than its surroundings, its outer SMFP layers are unable to follow the contraction and are left behind, as was the case in the LMFP mass shedding phase. At this point it is important to distinguish between two regions: the SMFP region and the core. Once $v \gtrsim v_0$, the mass of the SMFP region remains approximately constant. However, the core inside the SMFP region continues to shed mass, following the self-similar solution with $\zeta \simeq 0.16$, which gives $M_c \propto v_c^{-2.39}$. This is faster than the  $M_c \propto v_c^{-2}$ of the constant cross section case, leading to a lighter  core at GR instability.

As for constant cross sections, we build semi-analytic expressions for $t_{\rm GR}$ and $M_{\rm GR}$ by chaining the self-similar phases and account for the non-self-similar transitions between regimes with correction functions calibrated on our runs. The details of this derivation are discussed in App.~\ref{app:semi_analytic}. 

\begin{figure}[t]
  \centering
\includegraphics[width=0.99\linewidth]{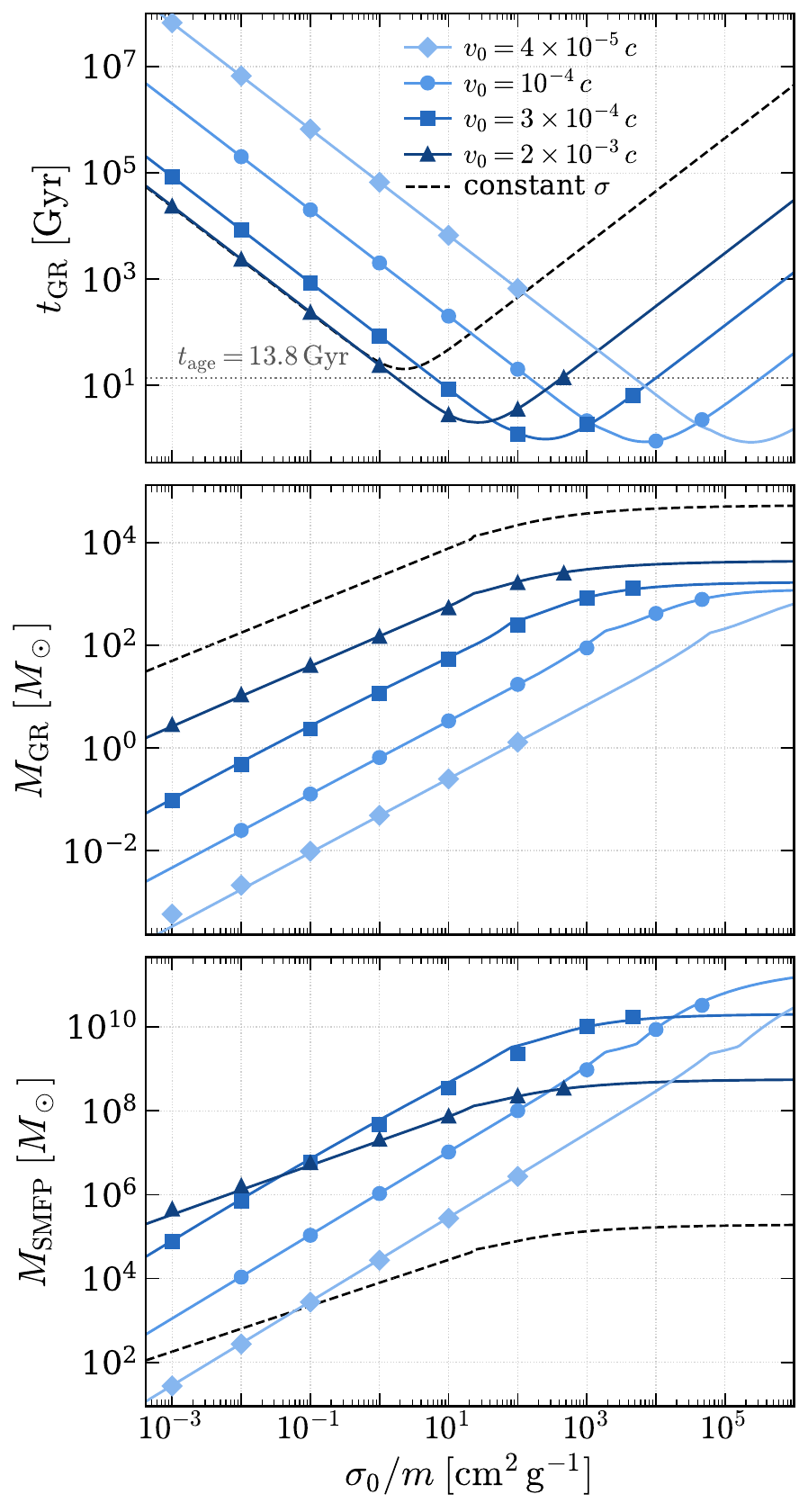}
\caption{ \textbf{\boldmath Time, core mass and SMFP mass at the GR instability for a velocity-dependent cross section.} We use the benchmark halo with the cross section of Eq.~\eqref{eq:sigma_v}, as a function of $\sigma_0/m$. \emph{Top:} time to reach the GR instability, $v_c=0.3\,c$. \emph{Middle:} King mass of the core at the onset of the GR instability. \emph{Bottom:} mass of the SMFP region ($K_n<1$) at $v_c=0.3\,c$. Light to dark: $v_0/c=4\times10^{-5}$, $10^{-4}$, $3\times10^{-4}$ and $2\times10^{-3}$. Points are runs that reach $v_c=0.3\,c$; solid lines are Eqs.~\eqref{eq:tGR_vdep}, \eqref{eq:MGR_vdep} and~\eqref{eq:M_SMFP_vdep}. The dashed line shows the constant cross section case, extrapolated as in Fig.~\ref{fig:fits}.}
  \label{fig:tGR_MGR_vdep}
\end{figure}

In Fig.~\ref{fig:tGR_MGR_vdep} we show how $t_{\rm GR}$, $M_{\rm GR}$, and the mass of the SMFP region at collapse, $M_{\rm SMFP}$ (where $K_n<1$), depend on $\hat\sigma_0$ and $v_0$, for our benchmark halo. The data points are from runs that have reached all the way to collapse while the lines show the results from our semi-analytic functions. The dependence of $t_{\rm GR}$ (top panel) on $\hat\sigma_0$ follows directly from Eq.~\eqref{eq:tGR_vdep}. At small cross sections the collapse is dominated by the LMFP conduction time Eq.~\eqref{eq:t_lmfp}, $t_{\rm GR}\propto1/\hat\sigma(v_{c,0})$, so lowering $v_0$ only shifts the curves to larger $\hat\sigma_0$, by a factor $[1+(v_{c,0}/v_0)^2]^2$. At large cross sections the SMFP conduction time, Eq.~\eqref{eq:t_smfp}, dominates.  Once $v_c\gtrsim v_0$ the collapse accelerates and the collapse happens in a finite time just after the crossing into the $\sigma\propto v^{-4}$ regime. The SMFP time then grows only as $\hat\sigma_0v_0$, instead of $\hat\sigma_0\,(0.3c)$, which can make the collapse much faster.

The minimum of $t_{\rm GR}$ sits where the SMFP time $t_S$ is the same as the LMFP time $t_L$. Here, we estimate this minimum time, applying some of the formalism used to derive the semi-analytic fits shown in Fig.~\ref{fig:tGR_MGR_vdep} (see App.~\ref{app:semi_analytic} for more details). For $v_0\ll v_{c,0}$, using the analytic extrapolation from Eq.~\eqref{eq:tGR_vdep}, the term that grows in $\sigma_0$ is $t_S=(1.125-\tfrac13)\,\hat\sigma(v_{c,0})\,v_{c,0}/G$ while the term that decreases in $\sigma_0$ is $t_L=216.4/[\hat\sigma(v_{c,0})\,\rho_sv_s]$. The ratio of the two regimes is then $t_L/t_S=15\, K_{n,0}^2$, solving for $15\, K_{n,0}^2=1$ then gives the shortest $t_{\rm GR}$ at 
\begin{equation}
\begin{aligned}
    \hat\sigma_0(t=t_{\rm min}) &=0.066\left(\frac{v_s}{v_0}\right)^4 (\rho_s r_s)^{-1}\\ &\simeq0.57\left(\frac{v_0}{10^{-3}c}\right)^{-4}{\rm cm^2\,g^{-1}}\,.
\end{aligned}
\end{equation}
This corresponds to a fastest possible collapse of our halo of approximately $t_{\rm min}=78\, r_s/v_s\approx 0.845 \,$Gyr, which is the minimum for velocity dependent cross sections whenever the baryonic effect is negligible. These results carry over to any NFW halo, since $t_{\rm GR}$ scales as $r_s/v_s$ and depends on the halo only through $v_0/v_s$ and $\hat\sigma_0\rho_sr_s$.

As for constant cross sections, $M_{\rm GR}$ (middle panel) grows with $\hat\sigma_0$, since a larger cross section ends the strong LMFP mass loss earlier, and flattens once the core forms in the SMFP. Lowering $v_0$ moves the curves to larger $\hat\sigma_0$ and lighter cores. 
At the fastest collapse for $v_0\lesssim v_{c,0}$ the final unstable core mass has $M_{\rm GR}\simeq300\,M_\odot$, an order of magnitude lighter than the fastest constant cross section core, and the heaviest cores reach only $\sim1/50$ of the constant cross section maximum. 

However, once the core is in the SMFP regime with $\hat\sigma\propto v^{-4}$, it evolves faster than its surroundings and the mass of the whole SMFP region, $M_{\rm SMFP}$ (bottom panel), remains nearly frozen. As a result, for the fastest collapse $M_{\rm SMFP}$ can be more than $10^4$ times larger than for a constant cross section with the same $\hat\sigma_0$. Therefore, {\it the SMFP region at collapse can exceed the final core mass by many orders of magnitude}.
This is important because, after the onset of the GR instability, it is unclear which part of the halo collapses promptly and which can remain
metastable and undergo slow accretion. Using a relativistic fluid treatment, Ref.~\cite{Gu:2026ode} found that the dense SMFP core left around the newly formed black hole falls in almost freely, while the surrounding LMFP envelope is accreted more slowly. It is unclear, however, whether angular momentum, which is absent in their spherically symmetric setup, can be neglected in this phase: the infall is driven by the loss of central support, and may be too fast for viscosity to transport angular momentum outwards as it does during the gravothermal catastrophe~\cite{Feng:2020kxv}.

\section{Conclusions}
In this work, we characterized the gravothermal evolution of self-interacting dark matter halos from core formation to the onset of the GR instability, combining a new numerical code with a semi-analytic framework based on self-similar solutions.
The code is numerically stable, adaptive, conserves energy and mass by construction, and its cost per step is linear in the number of shells, allowing it to evolve the core deep into the SMFP regime, even in the presence of steep baryonic profiles. In cases where it stalls, we used self-similar solutions to follow the evolution to the GR instability, and derived accurate semi-analytic expressions for the time to reach the GR instability, $t_{\rm GR}$, and the mass at that time, $M_{\rm GR}$, which apply to any initial NFW halo. 

In general, the core evolves through a competition between heat conduction, compressional work, and mass loss. For constant cross sections, the core typically first collapses in the LMFP regime where its outer layers decouple and it rapidly sheds mass, while becoming denser and hotter. It then enters the SMFP regime, where it sheds mass more slowly. 
Regarding this phase, we presented a novel class of self-similar solutions in which the core undergoes evaporation-like mass loss, i.e., it contracts and heats up at constant total energy. To our knowledge this is the first semi-analytic description of the deep SMFP phase. Using these new self-similar scalings, we presented accurate semi-analytic expressions for $t_{\rm GR}$ and $M_{\rm GR}$ that include the SMFP stage up until the GR instability, and are crucial to compute the final core mass. 
Since increasing $\hat\sigma$ shortens the LMFP stage but prolongs the SMFP one, $t_{\rm GR}$ is not monotonic and instead has a minimum value, in agreement with recent simulations~\cite{Gurian:2026tcr,vandenBosch:2026iyn}. For our benchmark halo, we found this minimum to be $\simeq20$\,Gyr at $\hat\sigma\simeq2\,{\rm cm^2\,g^{-1}}$. Therefore, no constant cross section can collapse this halo within the age of the Universe. We also found that, once the mass loss is followed all the way to the instability, $M_{\rm GR}$ is at most $\sim10^{-6}$ of the halo mass for our benchmark halo.

Baryons have previously been suggested as a possible mechanism for speeding up the time to collapse, by deepening the central potential~\cite{Feng:2020kxv,Zhong:2023yzk,Feng:2025rzf}. In this work, we revisited this mechanism, by modeling baryons via a static density profile with arbitrary slope. We found that the impact of baryons is highly non-trivial due to a combination of effects. On the one hand, they can significantly speed up the collapse due to the deeper total potential, although we found that this effect is smaller than previously claimed. On the other hand, we showed for the first time that an SIDM core dominated by the baryonic potential can acquire a positive heat capacity, which stalls the collapse. We also studied the final mass of the core at the onset of GR instability and found much lower masses compared to previous studies, as a consequence of significant mass loss during the collapse.

We remark that we treated the baryons as a static external potential as in Refs.~\cite{Feng:2020kxv,Feng:2025rzf,Zhong:2023yzk}. Since the two components are assumed to couple only gravitationally, the SIDM can in principle reshape the baryons only once it contributes appreciably to the central potential. We therefore expect the baryonic response to matter only while the two central densities are comparable, and to be a small correction to the collapse time. The intrinsic evolution of the baryons, also neglected here, could be potentially important if it occurs on timescales shorter than the collapse time. In particular, if much of the baryonic mass is in stars or compact objects, dynamical friction and mass segregation could transfer energy to the SIDM and oppose the collapse. We leave a self-consistent treatment of both components to future work.

In addition, we investigated velocity-dependent cross sections that transition from a constant value at low velocities to $\sigma/m\propto v^{-4}$ above a characteristic velocity $v_0$. We found that such a velocity dependence can significantly accelerate the SMFP stage of collapse. As the core heats up, the decreasing cross section enhances the efficiency of conductive heat transport, overcoming the progressive slowdown characteristic of the constant-cross-section case. For our benchmark halo, the minimum collapse time drops from $\simeq20$ to $\simeq0.85$~Gyr, even in the absence of baryons. This acceleration comes at the expense of a lighter GR-unstable core, with $M_{\rm GR}\simeq300\,M_\odot$ at the fastest collapse, roughly an order of magnitude below the corresponding constant-cross-section result. Remarkably, however, the collapsing core is surrounded by an SMFP envelope several orders of magnitude more massive. The subsequent evolution of this envelope may therefore be decisive in determining the mass of the resulting black hole seed.

At fixed $\hat{\sigma}_0\rho_s r_s$ and $v_0/v_s$, the gravothermal evolution of an NFW halo is universal in units of $t_0=(4\pi G\rho_s)^{-1/2}$, speeding up the collapse for denser halos~\cite{Yang:2022zkd}. A key result of this work is then that the mechanisms accelerating gravothermal collapse operate at different stages of the evolution and can therefore act together: the halo density sets the overall dynamical timescale, baryons can accelerate the LMFP stage, and velocity-dependent self-interactions can shorten the SMFP stage. \emph{The combined action of these mechanisms can open up the possibility of gravothermal collapse at redshifts as high as $z\gtrsim10$}.

The framework developed in this work enables a systematic exploration of the interplay between halo properties, baryonic distributions and SIDM microphysics. In a forthcoming work, we will apply it to high-redshift halos to assess whether gravothermal collapse can produce black hole seeds sufficiently massive and sufficiently early to account for the supermassive black holes and Little Red Dots observed by JWST. Our code will be released publicly upon publication.

\begin{acknowledgments}
The Authors are grateful to Hai-Bo Yu for useful discussions. DA would like to acknowledge some useful discussions with Luca Marsili, and Takeshi Kobayashi. RC would like to thank Piero Ullio for the many helpful discussions and tips through this project and Annalisa Celotti for her guidance and encouragement during the development of this work.

RC, DA and DG acknowledge support from the Research grants TAsP (Theoretical Astroparticle Physics). DG also received support from TEONGRAV funded by INFN.
DA acknowledges support from the Generalitat Valenciana grants CIGRIS/2021/054 and CIBEFP/2024/100, and grant PID2023-151418NB-I00, which is funded by MCIU/AEI/10.13039/501100011033/ FEDER, UE. DA is currently supported by an INFN postdoctoral fellowship, awarded under call no.~28201/2025. This work is supported by the European Research Council (ERC) Advanced Grant De Tenebris (grant agreement No. 101198798).

Agentic AI tools, mainly Claude Code, were used for language editing, code assistance, and to confirm mathematical results. The Authors take full responsibility for the content of the manuscript.

\end{acknowledgments}

\appendix

\section{The algorithm}
\label{app:algorithm}
As discussed in the main text, we evolve the SIDM halos with a new solver for the gravothermal fluid equations, Eqs.~\eqref{eq:gravothermal-1}--\eqref{eq:gravothermal-4}. In our new code, we build on the solvers of Refs.~\cite{Balberg:2002ue,Pollack:2014rja,Essig:2018pzq,Feng:2020kxv,Zhong:2023yzk,Feng:2025rzf}, incorporating several updates that we detail in this Appendix.

\subsection{Equations in code units}\label{app:code_units}
Following Refs.~\cite{Feng:2020kxv,Zhong:2023yzk,Feng:2025rzf}, we express lengths, densities, masses, times and velocities in units of $r_s$, $\rho_s$, $M_0 = 4 \pi \rho_s r_s^3$, $t_0 = \left( 4 \pi G \rho_s \right)^{-1/2}$, and $v_s = r_s/t_0$, such that $4 \pi G = 1$. The SIDM has one-dimensional velocity dispersion $v$, with specific internal energy $u = 3v^2/2$, and with pressure $P = \rho v^2 $. We also include the effects of a static baryonic potential, with enclosed mass $M_b(r)$, and described by the regularized power-law profile $\rho_b(r)$ of Eq.~\eqref{eq:Mb_powerlaw_cored}. Expressing $M(r)$ as the enclosed dark matter mass at a given $r$, and $M_{\rm tot} = M + M_b$, the relevant equations in code units are
\begin{align}
  &\frac{\partial M}{\partial r}=r^2\rho,
  &&\frac{\partial P}{\partial r}=-\frac{M_{\rm tot}\,\rho}{r^2},\nonumber\\
  &\frac{\partial u}{\partial t}+P\,\frac{\partial\rho^{-1}}{\partial t}
    =-\frac{\partial L}{\partial M},
  &&L=-r^2\kappa\,\frac{\partial u}{\partial r},
  \label{eq:app_fluid}
\end{align}
with the time derivative computed at a fixed mass $M$, and 
\begin{equation}
\kappa^{-1} = \frac{3}{2}\left[\frac{\hat\sigma}{2.13\,v}
            + \frac{3M_{\rm tot}}{\mathcal{C}\,\hat\sigma\,\rho^{2}v^{3}r^{3}}\right],
            \qquad \mathcal{C}=8.07 ,
  \label{eq:kappa_discrete}
\end{equation}
where we are using the harmonic mean as discussed in Eq.~\eqref{eq:kappa_conductivity}, and the scale height $H = v r^{3/2}/(3M_{\rm tot})^{1/2}$ which accounts for the total mass enclosed by both dark matter and baryons (see Eq.~\eqref{eq:scale_height_total_mass}).

\subsection{Discretisation}

\begin{figure}[t]
    {\centering
\includegraphics[width=\linewidth]{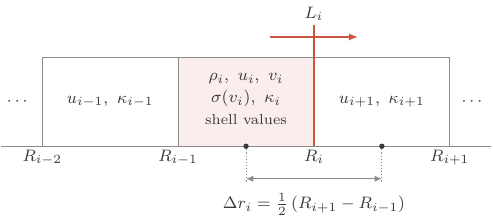}}
\caption{\textbf{Location of the discrete quantities on the Lagrangian grid.} Shell values ($\rho_i$, $u_i$, $v_i$, $\sigma(v_i)$, $\kappa_i$) are uniform within shell~$i$, between $R_{i-1}$ and $R_i$. The luminosity $L_i$ is computed on the edge $R_i$ and couples shells $i$ and $i+1$ through the gradient of $u$ between their centers, as shown in Eq.~\eqref{eq:flux_discrete}.}
\label{fig:shell_stencil}
\end{figure}

The halo is divided into $n$ spherical shells, as shown in Fig.~\ref{fig:shell_stencil}, with edges denoted by $R_0 < \dots < R_{n-1}$, and with fixed masses in each shell $\Delta M_i$, so that the mass $M_i$ enclosed by $R_i$ is constant in time. The shell values are taken as the average over each shell, and are explicitly written as 
\begin{align}
  \nonumber \rho_i &=\frac{\Delta M_i}{V_i},
  &&V_i=\frac{1}{3} \left( R_i^3-R_{i-1}^3 \right) , \\ 
  P_i &=\frac{2}{3}\rho_iu_i, &&v_i=(2u_i/3)^{1/2}.
  \label{eq:shell_averages}
\end{align}

The luminosity is computed on the edges of each boundary, where 
\begin{equation}
  L_i=\frac{R_i^2\,(\kappa_i+\kappa_{i+1})}{R_{i+1}-R_{i-1}}\,(u_i-u_{i+1}) \, .
  \label{eq:flux_discrete}
\end{equation}
We take the inner boundary conditions to be $R_{-1}=M_{-1}=L_{-1}=0$, such that no heat flows through the center. The code allows for several outer boundary conditions: a rigid wall, either insulating or in contact with a heat bath at the initial temperature of the edge, or an insulated free surface with zero external pressure. In this work we use a rigid, insulating wall at $R_{n-1}=R_{\rm max}$, with no heat flux, $L_{n-1}=0$, such that the outer boundary is fixed and the entire halo conserves mass and energy. This choice has a negligible effect on runs that result in collapse, since the pressure at the outer boundary is vanishingly small compared to that of the inner halo, and the thermal time there is much longer than the collapse time of the core.

\subsection{Initial conditions}\label{app:code_initial_cond}
We initialize the SIDM halo with an NFW profile, which in code units has density profile and enclosed mass given by $\rho=[r(1+r)^2]^{-1}$ and $M=\ln(1+r)-r/(1+r)$. We enforce hydrostatic equilibrium in the initial velocity dispersion such that 
\begin{equation}
  P(r) = \rho(r)\,v^2(r)=\int_r^\infty
  \frac{\rho(r')\,M_{\rm tot}(r')}{r'^2}\,dr'.
  \label{eq:jeans}
\end{equation}
Given $n$ initial radial shells, the initial halo is constructed as follows:
\begin{enumerate}
    \item The shell edges $R_i$ are generated with logarithmic spacing, such that $M_i = M(R_i)$ is computed at each edge, and the other quantities are computed at the shell centers (see Eq.~\eqref{eq:shell_averages} and Fig.~\ref{fig:shell_stencil}).
    \item We discretize Eq.~\eqref{eq:jeans}, via 
    \begin{equation}      P_i=P_{i+1}+\frac{M_{{\rm tot},i}\,(\rho_i+\rho_{i+1})\,(R_{i+1}-R_{i-1})}{4R_i^2},
\label{eq:P_discrete}
    \end{equation}
    integrating inwards from the outer radius boundary.
    \item The specific energy is then computed from the ideal-gas law, $u_i=3P_i/(2\rho_i)=\tfrac32v_i^2$.
\end{enumerate}
\subsection{Coupled implicit step}
Previous numerical gravothermal solvers applied an ``operator split'' by applying a conduction step at each fixed radius, and then restoring hydrostatic equilibrium at a fixed entropy~\cite{Pollack:2014rja,Essig:2018pzq,Feng:2020kxv,Zhong:2023yzk,Feng:2025rzf}. However, this framework does not conserve energy. Instead, here, we perform the conduction and relaxation steps at once, enforcing energy conservation for each shell. 

For each shell denoted by $(R^k_i,u^k_i)$ at time $t_k$, the unknown quantities are the new edge radii and energies $(R^{k+1}_i,u^{k+1}_i)$ at the next time step $t_{k+1}=t_k + \Delta t$. Extending this to the $n$ layers we have at each timestep, we then have $2n$ quantities to solve for. They satisfy $2n$ equations, which are just the discrete forms of Eqs.~\eqref{eq:app_fluid}. In particular, hydrostatic balance,  $\mathcal{A}_i$, must be satisfied at each edge, and energy conservation (the first law of thermodynamics), $\mathcal{B}_i$, must be enforced for each shell, such that
\begin{align}
  \mathcal{A}_i &\equiv \bar R_i^{\,2}\,\big(P^{k+1}_{i+1}-P^{k+1}_i\big)+\bar g_i=0,
  \label{eq:coupled_A}\\
  \begin{split}
    \mathcal{B}_i &\equiv \Delta M_i\,\big(u^{k+1}_i-u^k_i\big)
                  +P^{k+1}_i\,\big(V^{k+1}_i-V^k_i\big) \\
                  &\qquad +\Delta t\,\big(L^{k+1}_i-L^{k+1}_{i-1}\big)=0,
  \end{split}
  \label{eq:coupled_B}
\end{align}
where we have discretized via a backwards Euler step, and 
\begin{equation}
\bar R_i^{\,2}=\tfrac13\Big[\big(R^{k+1}_i\big)^2+R^{k+1}_iR^k_i+\big(R^k_i\big)^2\Big] .
\label{eq:R_i^2}
\end{equation}
The factor $\bar R_i^{\,2}$ is written in this way to be the average of $r^2$ over the path of edge $i$ during each step, so that $\bar R_i^{\,2}\, \delta R_i$ is exactly the volume it sweeps out, where $\delta R_i \equiv R^{k+1}_i-R^k_i$. The shell quantities $V^{k+1}_i$, $\rho^{k+1}_i=\Delta M_i/V^{k+1}_i$ and $P^{k+1}_i=\tfrac23\rho^{k+1}_iu^{k+1}_i$ are computed from the new $(R,u)$ through
Eq.~\eqref{eq:shell_averages}. The luminosity is then computed using the new energies of each shell, but the conductivities and radii from the old state, where 
\begin{equation}
L^{k+1}_i=\big(R^k_i\big)^2\,\frac{\kappa^k_i+\kappa^k_{i+1}}{R^k_{i+1}-R^k_{i-1}}\,
  \big(u^{k+1}_i-u^{k+1}_{i+1}\big).
\end{equation}
The gravitational force term $\bar g_i$ is computed from the gravitational potential energy of the dark matter. For shell $i$ this is 
\begin{equation}
  U_i=-\rho_i\int_{R_{i-1}}^{R_i}M(r)\,r\,dr
      +\rho_i\int_{R_{i-1}}^{R_i}\Phi_b(r)\,r^2\,dr,
  \label{eq:U_shell}
\end{equation}
where $M(r)=M_{i-1}+\tfrac13\rho_i(r^3-R_{i-1}^3)$ and $\Phi_b$ is the baryonic potential. $U_i$ depends only on
the edges $R_{i-1}$ and $R_i$, and the full gravitational potential energy can be written as $U(\mathbf{R})=\sum_i U_i(R_{i-1},R_i)$. The force on edge $i$ is the change in gravitational energy as that edge
moves, per unit displacement. Only the two shells it separates are affected,
\begin{equation}
  \bar g_i=\frac{\delta U_i+\delta U_{i+1}}{\delta R_i},
  \label{eq:gbar}
\end{equation}
where, moving the edges in order from the centre outward,
\begin{align}
  \delta U_i&=U_i\big(R^{k+1}_{i-1},R^{k+1}_i\big)-U_i\big(R^{k+1}_{i-1},R^k_i\big),\nonumber\\
  \delta U_{i+1}&=U_{i+1}\big(R^{k+1}_i,R^k_{i+1}\big)-U_{i+1}\big(R^k_i,R^k_{i+1}\big).
\end{align}
Because each of the edges is updated outwards, one at a time, the total change adds up to exactly the change in the total gravitational energy over the entire time step, such that $\sum_i\bar g_i\,\delta R_i=U(\mathbf{R}^{k+1})-U(\mathbf{R}^k)$. This is what allows the implicit step to conserve energy. By defining the total energy at each time step as $E^k=\sum_i\Delta M_i\,u^k_i+U(\mathbf{R}^k)$, we see that 
\begin{equation}
  \sum_i\mathcal{B}_i+\sum_i\delta R_i\,\mathcal{A}_i=E^{k+1}-E^k,
  \label{eq:energy_identity}
\end{equation}
since the work done by pressure in $\mathcal{A}_i$ cancels the $P\,dV$ terms in $\mathcal{B}_i$ (this is where the choice of $\bar R_i^{\,2}$ as in Eq.~\eqref{eq:R_i^2} was important), and the boundary terms vanish for $\delta R_{n-1}=L_{n-1}=0$. A complete time step therefore conserves the total energy by construction.

We solve Eqs.~\eqref{eq:coupled_A} and \eqref{eq:coupled_B} by Newton iteration, starting from the old state. We make use of the fact that at each step, only adjacent edges and shells are needed, so the Jacobian is block tridiagonal, and so each iteration of the algorithm has a computational cost of $\mathcal{O}(n)$.

A step is accepted once the relative residuals of all equations are sufficiently small (we use a tolerance of $10^{-12}$) and the energy error, given by the left-hand side of Eq.~\eqref{eq:energy_identity}, is at the level of floating-point error; otherwise the step is repeated with a smaller $\Delta t$.

\subsection{Adaptive time step and mesh}

The size of the time step is set by the conduction step. After each step, the next $\Delta t$ is chosen so that conduction changes the specific energy of any shell by at most a fraction $\epsilon$
\begin{equation}
  \Delta t_{k+1}=0.9\,\epsilon\left[\max_i
  \frac{|L_i-L_{i-1}|}{\Delta M_i\,u_i}\right]^{-1},
  \label{eq:dt}
\end{equation}
where $\epsilon$ is a user-defined parameter that we take to be $\mathcal{O} ( 10^{-2}\textup{--}10^{-3})$. 

After a specified number of steps (by default 50), the grid in radii is re-meshed. Any shell wider than a user defined tolerance is split into two at its half-mass radius, $R^3=\tfrac12(R_{i-1}^3+R_i^3)$. Both halves keep the density and specific energy of the original shell, so a split conserves $E$ exactly. Similarly, two neighbouring shells are merged if one is narrower than a set tolerance. Merging shells together does change the gravitational energy slightly, and we absorb this change in the merged shell's $u$, so that $E$ is again conserved. The innermost shell, which defines $\rho_c$, is never split or merged.

\label{app:stability}
\section{Stability of isothermal cores in an external potential}
\label{app:stability}

In this appendix we show that when a fixed external potential dominates the gravitational field, the SIDM settles into a static isothermal configuration that is stable, so the gravothermal catastrophe cannot occur.\footnote{The proof applies to any heat-conducting fluid, not only SIDM.} We present the argument for spherically symmetric external potentials, as in the rest of this work, but the proof does not rely on it, and extends directly to general external potentials and non-spherical perturbations. The assumptions are:
\begin{itemize}
    
\item The gravitational field is that of a fixed, spherical external potential $\Phi_{\rm ext}(r)$, which has a finite central value and is strictly increasing outwards in radius. We also assume that ${\rm d}\Phi_{\rm ext}/{\rm d}r\gg {\rm d}\Phi_{\rm self}/{\rm d}r$, so that the self-gravity of the matter itself is negligible.

\item The matter is able to exchange energy among its components and is composed of particles of mass $m$.

\item The boundary of the inner region does not exchange mass or heat with its surroundings. The evolution then conserves the mass $M_R$ and the energy $E_R$, as in the microcanonical setup described in Ref.~\cite{Antonov1962}.
\end{itemize}

Following Ref.~\cite{Antonov1962}, any non-spherical configuration can be rearranged, without changing the density of its fluid elements, into a spherical one with density decreasing outward. This leaves the mass, the thermal energy, and the entropy unchanged, while lowering the potential energy. Raising the temperature uniformly to restore the energy then increases the entropy. The entropy maximum at fixed mass and energy is therefore spherically symmetric.

We describe the matter locally by an isotropic Maxwellian, which maximizes the local entropy, with density $\rho$ and temperature $T$. The entropy of the region is
\begin{equation}
S=\frac{k_{B}}{m}\int_0^{R}4\pi \,r^2\rho\ln\frac{T^{3/2}}{\rho}\,{\rm d}r ,
\end{equation}
and the energy is 
\begin{equation}
 E_R=\int_0^R4\pi r^2\left(\tfrac32\frac{\rho}{m} k_{B}T+\rho\,\Phi_{\rm ext}\right)\,{\rm d}r \, .
\end{equation}

We extremize $S$ at fixed $M_R$ and $E_R$ with Lagrange multipliers $1/T_0$ and $\lambda$. For independent variations $\delta\rho(r)$ and $\delta T(r)$ we get
\begin{equation}
\begin{aligned}
&\delta S-\frac{\delta E_R}{T_0}-\lambda\,\delta M_R
=\frac{4\pi k_{\rm B}}{m}\int r^2\Big[\frac{3\rho}{2}\Big(\frac1T-\frac1{T_0}\Big)\delta T\\
&\ +\Big(\ln\frac{T^{3/2}}{\rho}-1-\frac{3T}{2T_0}-\frac{m\Phi_{\rm ext}}{k_{\rm B}T_0}-\frac{m\lambda}{k_{\rm B}}\Big)\delta\rho\Big]{\rm d}r .
\label{eq:first}
\end{aligned}
\end{equation}
This vanishes for
all $\delta\rho$ and $\delta T$ if and only if both terms in parentheses vanish. The first gives a uniform temperature, $T=T_0$. With $T$ constant, the second then
gives 
\begin{equation}
\rho(r)=\rho_0\,e^{-\Phi_{\rm ext}(r)/v_0^2},
\label{eq:iso_ext}
\end{equation}
with $\rho_0$ and $T_0$ fixed by $M_R$ and $E_R$ and where $v_0^2=\frac{k_{B}T_0}{m}$ is the squared velocity dispersion. This is the isothermal profile in hydrostatic equilibrium and it is the only configuration at which the first variation vanishes.

Let $\mathcal{F}=S-E_R/T_0-\lambda M_R$. Using the isothermal solution the second variation is
\begin{equation}
\begin{aligned}
\delta^2\mathcal{F}=-\frac{k_{B}}{m}\int4\pi r^2\left(\frac{(\delta\rho)^2}{\rho}
+\frac{3\rho}{2}\frac{(\delta T)^2}{T_0^2}\right){\rm d}r<0 .
\label{eq:d2S}
\end{aligned}
\end{equation}
Crucially $\Phi_{\rm ext}$ does not appear, because the potential energy is linear in $\rho$ unlike in the self-gravitating case. The isothermal profile is therefore a strict maximum of $S$ at fixed $M_R$ and $E_R$. 

This maximum is also global. For any $\rho$, the $\delta T$ term in Eq.~\eqref{eq:first} is positive for $T<T_0$ and negative for $T>T_0$, while at $T=T_0$ the $\delta\rho$ term is positive below the density of Eq.~\eqref{eq:iso_ext} and negative above it. Bringing any configuration to the isothermal profile therefore always increases $S$. As the matter exchanges energy among its components, its entropy can only increase, so every configuration with given $M_R$ and $E_R$ relaxes to the isothermal profile. Hence, in a dominating external potential, the gravothermal catastrophe cannot occur.
\section{Self-similar solutions}
\label{app:self-sim}

\begin{figure*}[t]
    \centering
    \includegraphics[width=\linewidth]{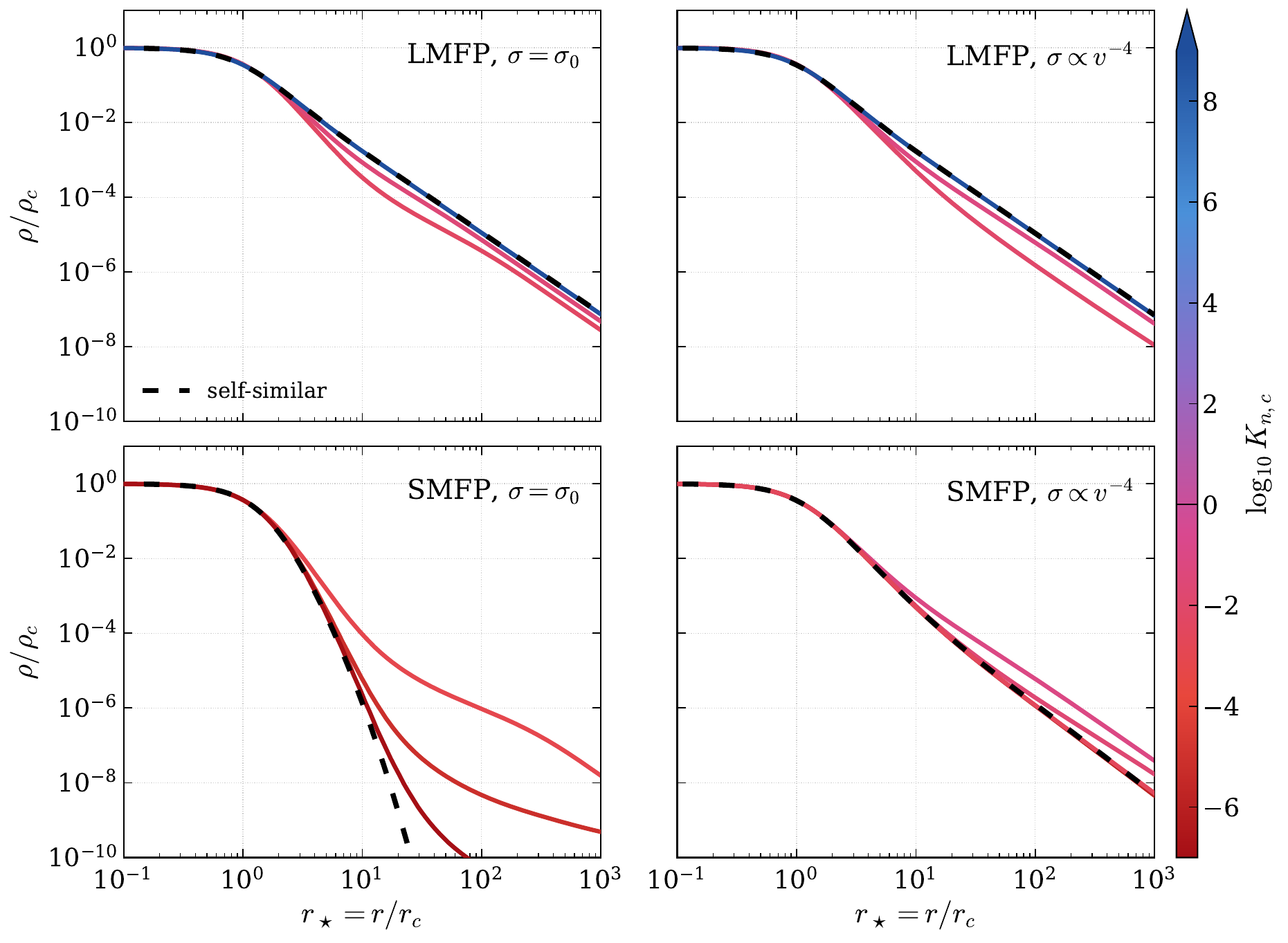}
    \caption{\textbf{\boldmath Comparison of the gravothermal runs with the self-similar solutions.} We show the density profiles from gravothermal runs, rescaled by their central values, $\rho/\rho_c$ against $r_\star=r/r_c$, at various stages while the core is in either the LMFP or SMFP regime. Colors give the central Knudsen number, from LMFP ($K_{n,c}>1$, blue) to SMFP ($K_{n,c}<1$, red). The black dashed curves are the self-similar solutions of Table~\ref{tab:selfsimilar}, with no free parameters. In both LMFP regimes and in the SMFP regime with $\sigma\propto v^{-4}$, the rescaled profiles converge onto the solution and, deep in each regime, follow it out to large $r_\star$. In the LMFP panels, the profiles match the self-similar solution deep in the collapse and then depart from it once the core enters the SMFP regime. For SMFP conduction with constant $\sigma$, the agreement extends outward as $K_{n,c}$ decreases.}
    \label{fig:Self_sim_solutions}
\end{figure*}
Following Refs.~\cite{Lynden-Bell:1980xip, Balberg:2001qg}, we recast the gravothermal equations in a self-similar, scale-free form. We look for solutions which can be decomposed into a time-dependent component multiplied by a fixed scale-free spatial profile. The ansatz for each of the key quantities is then
\begin{equation}
  \begin{aligned}
    r &= r_{c}(t)\,r_\star, &\qquad \rho &= \rho_{c}(t)\rho_\star(r_\star), \\
    v^2 &= v_{c}^2(t)\,v_\star^2(r_\star),&\qquad
    M &= 4\pi\rho_{c}r_{c}^3\,M_\star(r_\star), \\ L &= \tilde{L}(t)\,L_\star(r_\star), &\qquad
    \kappa &= \kappa_{c}(t)\,\kappa_\star(r_\star) ,
  \end{aligned}
  \label{eq:ansatz}
\end{equation}
where for the final relation to hold exactly, we require $\kappa\propto\rho^{\mu}v^{\nu}$, and where we have taken the time dependent quantities to be the central values as defined in the main text and $\tilde M\equiv4\pi\rho_{c}r_{c}^3$.

Substituting the relevant Eqs.~\eqref{eq:ansatz} into the mass equation, Eq.~\eqref{eq:gravothermal-1}, gives
\begin{equation}
  \frac{{\rm d}M_\star}{{\rm d}r_\star} = r_\star^2\rho_\star . \label{eq:self_1}
\end{equation}
Hydrostatic equilibrium, Eq.~\eqref{eq:gravothermal-2}, becomes
\begin{equation}
  \frac{{\rm d}(\rho_\star v_\star^2)}{{\rm d}r_\star} = -\,9\,\frac{M_\star\rho_\star}{r_\star^2},
  \label{eq:self_2}
\end{equation}
where the factor of 9 arises from our definition of $r_c$.
Separability of the flux equation fixes the luminosity scale, up to a constant, to the conductive luminosity of the core, $\tilde L = 4\pi r_c\,\kappa_c\,v_c^2\,{m}/{k_B} $. The flux equation, Eq.~\eqref{eq:gravothermal-3}, then becomes
\begin{equation}
  \frac{{\rm d}v_\star^2}{{\rm d}r_\star} = -\frac{L_\star}{r_\star^2\,\kappa_\star}. \label{eq:self_3}
\end{equation}
At fixed $M$ we have $\left({\partial r_\star}/{\partial t}\right)_M = -{M_\star}/{r_\star^2\rho_\star}({d\ln \tilde M}/{dt})$. Hence
\begin{equation}
{\left(\frac{\partial}{\partial t}\right)_M \ln\frac{v^3}{\rho}
= \frac{d}{dt}\ln\frac{v_c^3}{\rho_c}
- \frac{d\ln \tilde M}{dt}\frac{M_\star}{r_\star^2\rho_\star}\frac{d}{dr_\star}\ln\frac{v_\star^3}{\rho_\star}} ,
\end{equation}
and the energy conservation equation, Eq.~\eqref{eq:gravothermal-4}, becomes
\begin{equation}
  \frac{{\rm d}L_\star}{{\rm d}r_\star} = -\frac{k_B\rho_c r_c^2}{m\kappa_c}r_\star^2\rho_\star v_\star^2
  \left(\frac{{\rm d}}{{\rm d}t}\ln\frac{v_{c}^3}{\rho_{c}}
  - \frac{{\rm d}\ln \tilde M}{{\rm d}t}\frac{{\rm d}\ln\frac{v_\star^3}{\rho_\star}}{{\rm d}\ln M_\star}\right)
   .
  \label{eq:energy_sep}
\end{equation}
Since the left-hand side depends only on the scaled radius, the right-hand side must be independent of time. Time enters the right-hand side through two coefficients, one of which multiplies a function of radius that is not constant. For a self-similar solution to exist both coefficients must therefore be constant in time, which introduces two new constants
\begin{equation}
c_1 = \frac{k_B\,\rho_c r_c^2}{m\,\kappa_c}\,\frac{\mathrm{d}}{\mathrm{d}t}\ln\frac{v_c^3}{\rho_c}, \qquad
c_2 = \frac{k_B\,\rho_c r_c^2}{m\,\kappa_c}\,\frac{\mathrm{d}\ln\tilde M}{\mathrm{d}t}\, .\label{eq:sepconst}
\end{equation}
The energy equation, Eq.~\eqref{eq:energy_sep}, then becomes
\begin{equation}
  \frac{{\rm d}L_\star}{{\rm d}r_\star} = -\,r_\star^2\rho_\star v_\star^2
  \left(c_1 - c_2\,\frac{M_\star}{r_\star^2\rho_\star}\,
  \frac{{\rm d}}{{\rm d}r_\star}\ln\frac{v_\star^3}{\rho_\star}\right),
  \label{eq:self_4}
\end{equation}
so that all the gravothermal equations have been written in a scale-free form. Dividing the two constants and integrating gives $\rho_c^{1/2}r_c^3 \propto \big(\rho_c r_c^3\big)^{c_1/c_2}$. The central density is therefore a power of the core radius, $\rho_{c}\propto r_{c}^{-\alpha}$, with
\begin{equation}
  \frac{c_2}{c_1} = \frac{3-\alpha}{3-\alpha/2}, \qquad
  \tilde M\propto r_{c}^{3-\alpha}, \qquad v_{c}^2\propto r_{c}^{2-\alpha}. \label{eq:alpha}
\end{equation}
For $\kappa\propto\rho^{\mu}v^{\nu}$, the equation for $c_2$ then integrates to
\begin{equation}
  \rho_{c}\propto(t_\star-t)^{-\alpha/q}, \qquad
  q = 2 + \alpha(\mu-1) - \tfrac{1}{2}\nu(2-\alpha), \label{eq:time}
\end{equation}
so the core collapses in a finite time $t_\star$ whenever $q>0$~\cite{Lynden-Bell:1980xip}, and $t_\star$ is an integration constant that the self-similar equations leave undetermined and that is fixed by the state of the core at a reference time.

Regularity at the center together with the fact that the central quantities were chosen as the time-dependent scales then requires
\begin{equation}
  M_\star(0) = L_\star(0) = 0, \qquad \rho_\star(0) = v_\star(0) = 1 \;.
\end{equation}
For $q>0$, at large radii, the halo evolves more slowly than the core. Physical quantities must therefore be time-independent at large r. For this to hold while $r_{c}$ shrinks requires power-law tails:
$\rho_\star\propto r_\star^{-\alpha}$, $v_\star^2\propto r_\star^{2-\alpha}$.
Inserting these into~\eqref{eq:self_2} and~\eqref{eq:self_3} gives the outer boundary conditions
\begin{equation}
\begin{aligned}
     \lim_{r_\star\rightarrow\infty} \frac{r_\star \,v_\star^2\,(2\alpha-2)}{9\,M_\star} &=1, \\
  \lim_{r_\star\rightarrow\infty} \frac{(\alpha-2)\,r_\star\,\kappa_\star\,v_\star^2}{L_\star}&=1\;.
\end{aligned}
\end{equation}
Following Ref.~\cite{Lynden-Bell:1980xip}, we use $x=\ln(1+r_\star^2)$ as the independent variable, and $y_1=\ln(1+M_\star^{2/3})$, $y_2=\ln(1+L_\star/r_\star)$, $y_3=\ln\rho_\star$ and $y_4=\ln v_\star^2$ as the dependent variables, which are chosen to make all variables vary nearly linearly with one another across the mesh. On the regular solution each of these variables is smooth at $x=0$ and the central boundary conditions can be imposed there exactly as $y_1=y_2=y_3=y_4=0$. At $x=0$ itself, the ratios $M_\star/r_\star^3$ and $L_\star/r_\star^3$ appearing in the transformed equations are evaluated through their central limits, $1/3$ and $-c_1/3$ respectively. The outer conditions are imposed at a large but finite radius, where the profiles have already reached their power-law tails.

The problem then consists of four first-order equations, \eqref{eq:self_1}--\eqref{eq:self_3} and~\eqref{eq:self_4},
with two unknown constants, $\alpha$ and $c_1$ (or equivalently $c_1$ and $c_2$). The four central and two outer conditions are exactly the six conditions needed to fix the four profiles together with both eigenvalues. We solve this boundary-value problem by relaxation: the equations are discretised on a mesh in $x$, and the values of $y_i$ at every mesh point, together with $\alpha$ and $c_1$, are corrected simultaneously by Newton steps until the equations and all six boundary conditions are satisfied.

Newton steps need a starting guess close to the solution to converge correctly. For this we use the value of $\alpha$ and $c_1$ taken by computing the values of the Eqs.~\eqref{eq:sepconst} from the time evolution of the central quantities in the appropriate runs of the fluid solver deep in each respective regime. 

The conductivity enters the self-similar equations only through $\kappa=\kappa_{c}\kappa_\star$. We take $\kappa_{\rm SMFP}\propto v/\sigma(v)$ in the SMFP regime and $\kappa_{\rm LMFP}\propto\sigma(v)\rho^2\,v\,H^2$ in the LMFP regime. We define $\kappa_{c}$ as the conductivity evaluated with the central values, $\kappa_{c}=\kappa(\rho_{c},v_{c})$, using $3M/(4\pi r^3)\to\rho_{c}$ at the centre, and
$\kappa_\star=\kappa/\kappa_{c}$. For the profiles we consider this style of solution correctly resolves the behavior for cases where the core contracts more quickly than its atmosphere. The cases for which this is true are
\begin{equation}
\begin{aligned}
    \text{LMFP, } \sigma_0: &\quad
  \kappa_{c}\propto\rho_{c}v_{c}^3\,, &
  \kappa_\star&=\frac{\rho_\star^2v_\star^3\,r_\star^3}{3M_\star}\,,\\
  \text{LMFP, }  v^{-4}: &\quad
  \kappa_{c}\propto\rho_{c}v_{c}^{-1}\,, &
  \kappa_\star&=\frac{\rho_\star^2v_\star^{-1}\,r_\star^3}{3M_\star}\,,\\
  \text{SMFP, }  v^{-4}: &\quad
  \kappa_{c}\propto v_{c}^5\,, &
  \kappa_\star&=v_\star^5 \, ,
\end{aligned}
\end{equation}
where the first row is for constant cross section $\sigma_0$, and the second and third are for $\sigma \propto v^{-4}$. Because $M/r^3=4\pi\rho_{c}M_\star/r_\star^3$ scales with $\rho_{c}$ for $\alpha<3$, and since only $\alpha<3$ is physical, as otherwise
$\tilde M\propto r_{c}^{3-\alpha}$ would grow without bound as the core collapses, the global scale height leaves the equations separable.

However the situation is reversed for the constant SMFP regime which suggests a behavior consistent with negative $q$ values. For $q<0$ no frozen tail solution exists.

Beyond the core ($r_\star\gtrsim1$) the outer layers remain thermally coupled to it, the whole SMFP region takes part in the self-similar evolution. The profile must then be compact, with finite mass and energy. This requires $v_\star^2\to0$ as $r_\star\to\infty$, since with a non-zero temperature floor, the gas far out would be isothermal and, like any isothermal self-gravitating profile, would have a mass that diverges with radius.

For a compact profile the energy of the self-similar region is $\tilde M v_{c}^2E_\star$, with
\begin{equation}
  E_\star=\int_0^\infty\left(\tfrac32v_\star^2-9\,\frac{M_\star}{r_\star}\right)\,
  {\rm d}M_\star \;.
\end{equation}
Mass leaving through $r_\star\to\infty$ carries no energy, so the energy changes only through the luminosity at infinity, $L_{\star,\infty}$. Using $\tilde M v_c^2 \propto r_c^{5-2\alpha}$ we get
\begin{equation}
  (5-2\alpha)\,\tilde M v_{c}^2E_\star\,\frac{{\rm d}\ln r_{c}}{{\rm d}t}
  =-\tilde{L}L_{\star,\infty}.
\end{equation}
A compact, bound core ($E_\star<0$) has no matter at infinity to absorb or supply heat, so $L_{\star,\infty}=0$ and $\alpha=5/2$ exactly, independent of the conductivity. The outer conditions are therefore $L_\star\to 0$, which fixes
$\alpha$, and $v_\star^2\to0$, which fixes $c_1$. We then have four central and two outer conditions for four equations and two constants. 

With $\alpha=5/2$, outward integrations with $|c_1|$ too small tend to a non-zero temperature floor and a diverging mass, while those with $|c_1|$ too large reach $v_\star^2=0$ at a finite radius. We find the compact solution between the
two by bisection.

\begin{table}[!t]
  \centering
  \begin{tabular}{llcccc}
  \hline
  regime & $\sigma(v)$ & $\alpha$ & $c_1$ & $\zeta$ & $q$ \\
  \hline
  LMFP & $\sigma_0$       & 2.1777 & $-4.728\times10^{-3}$ & 0.784 & 2.267 \\
  LMFP & $\propto v^{-4}$ & 2.1909 & $-5.510\times10^{-3}$ & 0.764 & 1.905 \\
  SMFP & $\propto v^{-4}$ & 2.4554 & $-0.7752$             & 0.164 & 0.683 \\
  SMFP & $\sigma_0$       & $5/2$  & $-2.216$              & 0     & $-1/4$ \\
  \hline
  \end{tabular}
  \caption{Eigenvalues of the self-similar collapse for each conduction regime, and either constant or $v^{-4}$ dependence. We also include the corresponding $\zeta$ and $q$ values for reference.}
  \label{tab:selfsimilar}
\end{table}

The resulting eigenvalues, together with the corresponding $q$ and $\zeta=({5-2 \alpha})/({3-\alpha})$ values, for each regime considered in this paper are listed in Table~\ref{tab:selfsimilar}. In the three regimes with $q>0$ the solution has frozen power-law tails, and the core collapses in a finite time with $\rho_{c}\propto(t_\star-t)^{-\alpha/q}$. Using the local scale height, Eq.~\eqref{eq:local_H}, our solver reproduces $\alpha=2.208$ of Ref.~\cite{Lynden-Bell:1980xip} and $\alpha=2.190$ of Ref.~\cite{Balberg:2001qg}. Using instead our global scale height, Eq.~\eqref{eq:scale_height_total_mass}, changes $\alpha$ by less than $0.02$ but reduces $c_1$ by a factor of about four, because the conductivity of the frozen envelope is lower. In the SMFP regime with constant $\sigma$, $q<0$, and the collapse proceeds only as a power of time, $\rho_{c}\propto(t-t_\star)^{10}$, which at $t\gg t_\star$ corresponds to $v_c\propto t$, with $\alpha=5/2$ exactly and $\zeta=0$. The values of $\alpha$ and $c_1$ measured directly in our gravothermal runs, from eq.~\eqref{eq:sepconst} deep in each regime, agree with the eigenvalues to within a few percent.

Defining the central conduction time 
\begin{equation}
t_c \equiv \frac{\tilde M v_c^2}{\tilde L} = \frac{k_B\,\rho_c r_c^2}{m\,\kappa_c}
\end{equation}
gives ${\rm d}\ln r_c/{\rm d}t=c_1/[(3-\alpha/2)\,t_c]$ which integrates to
\begin{equation}
  t-t_\star=\frac{3-\alpha/2}{q\,c_1}\,t_c\;,
  \label{eq:D_time}
\end{equation}
valid for either sign of $q$. Inserting the eigenvalues of Table~\ref{tab:selfsimilar}, together with the definition of $r_c$ and the full conductivities of Eqs.~\eqref{eq:kLMFP} and~\eqref{eq:k_SMFP} evaluated at the center, gives, for constant $\hat\sigma$, $t_\star-t=198.8/(\hat\sigma\rho_c v_c)$ in the LMFP and $t-t_\star=1.062\,\hat\sigma v_c/G$ in the SMFP. For $\hat\sigma\propto v^{-4}$, it gives $t_\star-t=202.4/(\hat\sigma(v_c)\rho_c v_c)$ in the LMFP and $t_\star-t=1.125\,\hat\sigma(v_c)\,v_c/G$ in the SMFP.

Figure~\ref{fig:Self_sim_solutions} compares the self-similar solutions of Table~\ref{tab:selfsimilar} with the density profiles of our gravothermal runs. Each snapshot is rescaled by its own central values, $\rho/\rho_c$ against $r_\star=r/r_c$, so that a run evolving self-similarly would collapse onto a single curve. In every regime the rescaled profiles converge onto the corresponding solution as the collapse proceeds, confirming that the core is attracted to the self-similar evolution independently of its initial structure. This happens in all runs and for all parameters within the corresponding regimes.

The agreement is always best at the center and spreads outward, while further out the profile still reflects the earlier evolution. For SMFP conduction with constant $\sigma$ there is no frozen tail, the core follows the $\alpha=5/2$ solution once it is deep in the SMFP regime, and the agreement extends outward as $K_{n,c}$ decreases. In general it is unsurprising that the self-similar solution always matches  well to the numerical evolution. In the regime where the core evolves faster than the atmosphere, it contracts more rapidly and evolves on its own thermal dynamics, while for the cases where the core evolves more slowly it will push out mass from the outer regions and contract until it becomes isolated and then again will evolve on its own thermal dynamics. In both cases, this tends towards a scale free solution, and we hence expect all pure power-law scattering models in the form $\sigma\propto v^{-\beta}$ to end up either in the power-law tail regime ($q>0$) or the compact core regime ($q<0$), which in the SMFP will correspond to $\beta>1$ and $\beta<1$ respectively. The possible exception to this is the regime $q\sim 0$ where the halo evolves in unison.

\section{Semi-analytic expressions}
\label{app:semi_analytic}

In what follows we construct semi-analytic expressions for $t_{\rm GR}$ and $M_{\rm GR}$ from the piecing together of self-similar solutions, and calibration with  numerical runs. These semi-analytic functions allow us to accurately extrapolate our results into regimes that are not accessible by our code.

\subsection{Constant cross sections}

In the constant cross section case the evolution can be fully described by piecing together the LMFP and SMFP self-similar solutions with a small correction term that accounts for the intermediate regime.

In the LMFP stage $\hat\sigma$ enters only as an overall factor in the conductivity. Since the NFW halo is fully specified by $\rho_s$ and $r_s$, in units of these scales, the remaining equations and the initial conditions are parameter-free, and $\hat\sigma$ only sets the timescale of the evolution. Defining the dimensionless time $\tau \equiv \hat\sigma\rho_s v_s\, t$, every halo therefore follows the same trajectory in $\tau$ while it remains in the LMFP regime. A halo evolving purely in this regime would reach infinite central density and temperature at a universal $208.5/(\hat\sigma\rho_s v_s)$, where the coefficient is fitted to our runs.

However, the core leaves the LMFP regime whenever its Knudsen number reaches $K_{n,c}=1$, where we label the density and velocity dispersion at this time by $\rho_t=\rho_c(K_{n,c}=1)$ and $v_t=v_c(K_{n,c}=1)$. Beyond this point the core no longer follows the LMFP regime, so we subtract the remaining LMFP time from $t_{\rm L}$ and replace it with the time spent in the SMFP stage. From the LMFP self-similar solution, we have that a core contracts to infinite density and temperature in a time $t_{\rm collapse}= 198.8/(\hat\sigma \rho_c v_c)$. We can then substitute the values of the density and velocity dispersion at $K_{n,c}=1$ to obtain the time that we have to remove due to the SMFP entry, given by $198.8/(\hat\sigma \rho_t v_t)$. 

What remains is to determine $\rho_t$ and $v_t$ in terms of $\hat \sigma$, $\rho_s$ and $r_s$. In a self-similar collapse every central quantity scales as a power of the core radius $r_c$. In the LMFP regime $\rho_c\propto r_c^{-\alpha}$, while $v^2_c\propto r_c^{2-\alpha}$ where for our choice of $H$ the self-similar solution gives $\alpha=2.1777$, such that  $v_c\propto\rho_c^{0.041}$ and hence, $v_t \simeq v_c(\rho_t/\rho_c)^{0.041}$. Using $K_{n,c}=1$, and the values of $\rho_c$ and $v_c$ at the onset of the collapse gives
\begin{equation}
\begin{aligned}
    \rho_t &\simeq10.05\,\rho_s\,(\hat\sigma\rho_s r_s)^{-1.849}, \\
v_t &\simeq0.316\,v_s\,(\hat\sigma\rho_s r_s)^{-0.0755}.
\end{aligned}
\label{eq:rho_t_v_t}
\end{equation}

In the SMFP stage, the self-similar solution gives a constant heating rate, so that the time needed to reach a given central velocity grows linearly with it, as in Eq.~\eqref{eq:smfp_heating}. The time to reach the GR instability, $v_c = 0.3\,c$, is then $1.062\,{\hat\sigma\,(0.3\,c)}/{G}$ which dominates the time to reach GR instability at large cross sections. We then need to subtract the time that the halo does not spend in SMFP ($1.062\,\hat\sigma\,v_t/G$) in the early evolution and add the extra time that is spent in the slower non-self-similar regime during the transition between the two stages ($\zeta \ll 0$). Since the core enters the SMFP regime from the universal LMFP self-similar profile, and $K_{n,c}=1$ fixes $\rho_t=4\pi G/(\hat\sigma v_t)^2$, the duration of this transition can only scale with the SMFP conduction time at the transition, $\propto\hat\sigma v_t/G$. Calibrating this effect from our runs and subtracting the exit time gives a total transition time of $16.4\,\hat\sigma\,v_t/G$ such that the final semi-analytic expression for the time to reach GR instability is given by
\begin{equation}
t_{\rm GR}\simeq \frac{208.5}{\hat\sigma\rho_s v_s} - \frac{198.8}{\hat\sigma\rho_t v_t}+\frac{\hat\sigma}{G}\left(0.3186\,c+16.4\,v_t\right) .
\label{eq:tGR}
\end{equation}
Since when the core forms in SMFP the value of the LMFP and transition terms is always small, the same expression also accurately describes cores that form directly in the SMFP regime.

We can follow the same idea to write down the King mass of the core at the time of collapse. In this case, it is important to distinguish between cores that form in the LMFP or SMFP, where in the latter it bypasses the LMFP evolution. Assuming first that the core forms in the LMFP, then the initial core mass at the onset of the instability, $M_{c,0}\simeq\,\rho_s r_s^3 $, has corresponding velocity dispersion and density given by $v_{c,0}\simeq0.2974 v_s$ and $\rho_{c,0}\simeq2.36\,\rho_s$. Including an extra 2.62 factor to account for the non-self-similar stage of the evolution where the mass loss is suppressed we get
\begin{equation}
    M_{\rm GR} \simeq 2.62\,M_{c,0}\left(\frac{v_t}{v_{c,0}}\right)^{-9.25}\left(\frac{0.3c}{v_t}\right)^{-2}.
    \label{eq:MGR_LMFP}
\end{equation}
The exponents in Eq.~\eqref{eq:MGR_LMFP} are obtained from the self-similar solutions and only the factor of 2.62 is calibrated to our runs. 

If the core instead forms in the SMFP we must also account for the fact that the core accretes mass from the surrounding SMFP region while it heats, which occurs for roughly a factor of four in $v_c$, before joining the standard self-similar evolution. The larger the initial SMFP region, the larger this mass gain, and we find numerically that the mass of the core at formation increases proportionally to the square root of the gravitational self-binding energy of the SMFP region of the initial NFW profile, given by
\begin{equation}
  U_{\rm SMFP,NFW}=4\pi G\int_0^{r_{\rm SMFP}}  M_{\rm NFW}\,\rho_{\rm NFW}\,r\,\mathrm{d}r\;,
\end{equation}
where $r_{\rm SMFP}$ is the radius where $K_n(r_{\rm SMFP})=1$, and $\rho_{\rm NFW}(r)$ and $M_{\rm NFW}(r)$ are the density and enclosed mass of the initial NFW profile, Eq.~\eqref{eq:nfw}. Matching the linear coefficient from our runs gives
\begin{equation}
M_{\rm GR} \simeq \frac{M_{c,0}v_{c,0}^2}{(0.3c)^2}\left(2.62+1.08\sqrt{\frac{U_{\rm SMFP, NFW}}{M_{c,0}v_{c,0}^2}}\right).
\label{eq:MGR_SMFP}
\end{equation}
The resulting fits are at most $10\%$ off for our extrapolated masses from the runs and $3\%$ off for the extrapolated time. Since the equations and the NFW initial conditions are parameter-free in units of $r_s$, $\rho_s$ and $v_s$, the runs and the semi-analytic expressions can be written in a scale-free form, with $\hat\sigma$ in units of $1/(\rho_s r_s)$, time in units of $r_s/v_s = (4\pi G\rho_s)^{-1/2}$ and mass in units of $4\pi\rho_s r_s^3$. In these units, the result depends only on $\hat\sigma\rho_s r_s$ and on the GR threshold $0.3c/v_s$, so they apply to any NFW halo after this rescaling. Although Eqs.~\eqref{eq:MGR_LMFP} and \eqref{eq:MGR_SMFP} are calibrated on the mass inside the King radius at the onset of the GR instability, they extend directly to any other part of the SMFP region. For any reasonably large cross section, for our benchmark halo ($\hat\sigma\gg10^{-38}\;$cm$^2$/g), at the onset of GR instability,  the core is deep in the SMFP evolution, so the mass inside any radius $r$ can be approximated by taking the fixed multiple of $M_c$ that is contained within $r/r_c$ in the self-similar solution. As two key examples, the mass in the region with $\rho\geq\rho_c/10$ at collapse is obtained by multiplying by $2.25$, and the mass of the entire SMFP region by $3.61$. Both results are matched well in our numerical results, always below $5\%$ error near the end of our runs, even though the outer SMFP region does not follow the self-similar evolution accurately. This is because deviations from it occur in the outer region where the density has already decreased exponentially from the center. The self-similar profile decreases sharply in density as a function of radius, such that $99.97\%$ of the mass is contained within $10\,r_c$, so the outer region, although not self-similar, does not contribute more than a few percent of the total mass.

\subsection{Baryons}

The same construction extends to the static baryonic profiles of Sec.~\ref{sec:baryons}. Since the baryonic potential is fixed and independent of $\hat\sigma$, in the LMFP stage $\hat\sigma$ still only sets the clock of the evolution, and for a given baryonic profile every halo follows the same trajectory in $\tau$. The baryons can thus only rescale the LMFP stage by a factor $k$, which depends on the baryonic profile but not on $\hat\sigma$.

The baryons affect the evolution only while they dominate the enclosed mass around the core. Once the core becomes self-gravitating, $\rho_c \gg \rho_{b,c}$, it evolves as in the baryon-free case. When this happens in the LMFP stage, $k$ rescales the LMFP and transition terms of Eq.~\eqref{eq:tGR}. When the core instead only becomes self-gravitating deep in the SMFP stage, the collapse time is dominated by the linear growth of $v_c$ in that regime, and the effect of the baryons on $t_{\rm GR}$ is negligible. Fitting $k$ for each baryonic profile on a single LMFP dominated run, the time to reach the GR instability is
\begin{equation}
t_{\rm GR}\simeq k\left(\frac{208.5}{\hat\sigma\rho_s v_s}-\frac{198.8}{\hat\sigma\rho_t v_t}+\frac{16.4\,\hat\sigma v_t}{G}\right)+0.3186\,\frac{\hat\sigma\, c}{G},
\label{eq:tGR_b}
\end{equation}
where $\rho_t$ and $v_t$ are the baryon-free values taken from Eq.~\eqref{eq:rho_t_v_t}. With $k$ fitted to the $\hat\sigma=10^{-3}\,{\rm cm^2\,g^{-1}}$ run of each baryon profile, Eq.~\eqref{eq:tGR_b} reproduces $t_{\rm GR}$ to within $13\%$ for all the runs we performed. A similar rescaling cannot be applied to $M_{\rm GR}$. While $t_{\rm GR}$ is dominated by the LMFP stage, whose duration the baryons simply shorten, $M_{\rm GR}$ is set by the mass and temperature of the core when it becomes self-gravitating. These are determined by the velocity dispersion required for hydrostatic equilibrium in the baryon-dominated region and by the shape of the isothermal profile within the baryonic potential, both of which depend non-linearly on both the depth and shape of that potential. Once the core becomes self-gravitating, its mass is further modified by its interaction with the surrounding SIDM, by an amount that depends on the state of the core at that time. The combination of these non-linear effects, whose relative importance varies with both the baryon profile and $\hat\sigma$, makes it difficult to capture $M_{\rm GR}$ with a simple semi-analytic expression, and we therefore present only the numerical results in this work.

\subsection{Velocity-dependent cross sections}
Similarly to what was done for constant cross sections, we build $t_{\rm GR}$ and $M_{\rm GR}$ by piecing together the self-similar phases of evolution, and account for the non-self-similar transitions between regimes with correction functions calibrated on our runs. With our choice of $\hat\sigma(v)$ the core can now go through four self-similar phases: LMFP or SMFP, with $\hat\sigma$ either flat ($v_c\ll v_0$) or $\propto v^{-4}$ ($v_c\gg v_0$). Which phases of evolution occur, and in which order, depends on the ordering between $v_0$, $v_{c,0}$, $v_t$ and 0.3$\,c$. Because the onset of the instability is set purely by the thermodynamic properties of the core, its properties at the beginning of collapse ($v_{c,0}$, $\rho_{c,0}$, $M_{c,0}$) keep the same value as in the constant cross section case. 

To locate the SMFP entry, and hence $v_t$ and $\rho_t$, we follow the core along the self-similar LMFP track until $K_{n,c}=\sqrt{4\pi G}/[\hat\sigma(v_c)\,v_c\,\rho_c^{1/2}]=1$, but now with the cross section evaluated at the core velocity. Starting from the cored state ($v_{c,0}\simeq0.2974\,v_s$, $\rho_{c,0}\simeq2.36\,\rho_s$), the LMFP self-similar solutions, for their respective $\alpha$ value, give $\rho_c\propto v_c^{2\alpha/(\alpha-2)}$. Along this track, using $v_b=\max(v_0,v_{c,0})$ and plugging in the respective $\alpha$ values we get
\begin{equation}
 \rho_c=\rho_{c,0}\left(\frac{\min(v_c,v_b)}{v_{c,0}}\right)^{24.5}\left(\frac{\max(v_c,v_b)}{v_b}\right)^{22.95},
\end{equation}
and $v_t$ is the root of $K_{n,c}(v_t)=1$, which we solve numerically. In the two limits it has a closed form, $v_t\simeq0.316\,v_s\,(\hat\sigma(v_{c,0})\rho_sr_s)^{-0.0755}$ as before if $v_t\ll v_0$, and
$v_t\simeq0.326\,v_s\,(\hat\sigma(v_{c,0})\rho_sr_s)^{-0.118}$ if $v_0\ll v_{c,0}$. The density at the entry then follows directly from $K_{n,c}=1$.

In the LMFP stage, for all pure power-law velocity dependences with $-{\rm d}\ln \sigma/{\rm d}\ln v<20$, the equations are scale free and the time is dominated by the earliest stage of the collapse when $v_c\simeq v_{c,0}$ such that the LMFP time scales as $t_L\propto 1/(\hat\sigma(v_{c,0})\,\rho_s v_s)$. Since nearly all of the LMFP time is spent within a few per cent of $v_{c,0}$, only the behavior of $\hat\sigma$ there matters, for $\hat\sigma\propto v^{-4}$ the pure LMFP core collapse happens in $216.4/(\hat\sigma(v_{c,0})\rho_s v_s)$ unlike the 208.5 of the constant cross section. To match these regimes correctly we weight the correction by how deep the core is at formation in the $v^{-4}$ regime using $1/[1+(v_0/v_{c,0})^2]$. In the SMFP, Eq.~\eqref{eq:t_smfp} implies that the time per logarithmic increase of $v_c$ scales as $\hat\sigma(v_c)\,v_c/G$, so
${\rm d}t={\rm d}v_c\,S\,\hat\sigma(v_c)/G$, where the dimensionless clock $S$ is set by the collapse rate of the self-similar SMFP
solution. For a power-law $\hat\sigma\propto v^{-a}$ the SMFP collapse is self-similar, and its eigenvalues fix the clock, which for $a=0$ is $S=1.06$, while for $a=4$ is $S=3.37$. When $\hat\sigma$ turns between the two regimes, the local value changes as the core heats, and the core should follow the self-similar solution for its local velocity dependence $S(a)$. Solving the self-similar SMFP problem for $0\le a\le4$ gives $S(a)$ within a few per cent of a straight line between the two end points, so that $S\simeq1.06+2.31\,a/4$.

The transition into the SMFP is not self-similar. As in the constant cross section case, where $K_{n,c}=1$ combines the second and third terms of Eq.~\eqref{eq:tGR} into a single entry term, its cost depends only on the conditions at the entry so it can be written as $t_{\rm transition}\propto\,\hat\sigma(v_t)v_t/G$ times some fixed constant. Measuring the time right after the entry in our runs fixes the constant pre-factor at a value $\sim3$, whether $\hat\sigma$ is flat or $\propto v^{-4}$ at the entry. A core that forms in the SMFP goes through the same transition at its formation density $\rho_{c,0}$.\footnote{Note that we can safely ignore this effect in the constant cross section case because, given the scalings of SMFP cores with constant cross sections, it is a very small correction.} If it forms deep in the SMFP, our runs give a prefactor $\simeq-1/3$. We interpolate linearly in $K_{n,0}$ between these limits to obtain a general fit of this transition time. With $\xi\equiv\min(K_{n,0},1)$ and $v_e=\max(v_t,v_{c,0})$ the total time to collapse can then be written as
\begin{equation}
\begin{aligned}
    t_{\rm GR}&\simeq\frac{208.5}{\hat\sigma(v_{c,0})\rho_sv_s}\left[1+\frac{0.038}{1+(v_0/v_{c,0})^2}\right]\\&+\frac{(10\xi-1)\hat\sigma(v_e)v_e}{3\;G}+\int_{v_e}^{0.3c}\frac{\hat\sigma(v)}{G}\Big[1.06+\frac{2.31\;v^2}{v^2+v_0^2}\Big]dv.
    \label{eq:tGR_vdep}
\end{aligned}
\end{equation}

The core mass follows from the self-similar mass loss of each phase the core goes through
\begin{equation}
  M_{\rm GR}\simeq M_{c,0}\prod_{i=1}^{N-1}\left(\frac{v_{i+1}}{v_i}\right)^{\tfrac{-2}{1-\zeta_i}}
  \,T\!\left(\frac{v_0}{v_e}\right) F\left(\hat\sigma_0,v_0\right).
  \label{eq:MGR_vdep}
\end{equation}
Here $v_1=v_{c,0}<v_2<\dots<v_N=0.3c$ are the velocities at which the core changes phase. During phase $i$, from $v_i$ to $v_{i+1}$, the core follows the self-similar solution of that phase, with the exponents $-2/(1-\zeta_i)$ given by the self-similar solution. A turnover of $\hat\sigma$ during the LMFP changes the core structure by $\sim0.1\%$ and needs no correction. The two remaining factors account for the other transitions, LMFP to SMFP and isothermal to collapsing core in the case where the core forms in SMFP. 

The factor $T$ collects the departures from self-similarity around the SMFP entry. Integrating the slopes $d\ln M_c/d\ln v_c$ measured along each type of SMFP transition in our runs gives $T\simeq0.42$ when $\hat\sigma$ falls as $v^{-4}$ at the SMFP entry, and $T\simeq2.62$ from the constant cross section fit of Eq.~\eqref{eq:MGR_LMFP}. In between the two regimes, $\hat\sigma$ turns over while the transition is still occurring. Since $v_e$ and $v_0$ are the only velocity scales at the transition, $T$ can only depend on $v_0/v_e$, we calibrate a power-law from our runs to connect the two regimes and obtain
\begin{equation}
  T=\min\left[2.62,\ \max\left(0.42,\ 0.685\,(v_0/v_e)^{3/8}\right)\right].
\end{equation}
The last factor $F$ accounts for cores that form in the SMFP, which accrete mass from the surrounding SMFP region while heating before joining the self-similar evolution. How much mass the core gains depends again on how $\hat\sigma$ behaves during this phase, as in the constant cross section case the amount of extra mass grows with the square root of the self-binding energy of the SMFP region of the initial NFW. The coefficient is $0.94$ for $\hat\sigma\propto v^{-4}$ and $1.08/2.62=0.412$ for a constant cross section (Eq.~\eqref{eq:MGR_SMFP}). Since the mass-gain occurs mostly while $v_c<4v_{c,0}$ we interpolate at the middle point $v_c=2v_{c,0}$ linearly in the local logarithmic slope of $\hat\sigma$ and obtain
\begin{equation}
  F=1+\left(0.412+\frac{0.53}{1+(v_0/2v_{c,0})^2}\right)\sqrt{\frac{U_{\rm SMFP,NFW}}{M_{c,0}v_{c,0}^2}}\;.
\end{equation}

The SMFP region, on the other hand, is many orders of magnitude more massive than the $3.61\,M_{\rm GR}$ of the constant cross section case, and its dynamics are more complicated. For $\hat\sigma\propto v^{-a}$ with $a>1$ the core has a runaway collapse and the outer SMFP region remains frozen. Two regimes can occur, the first is an SMFP region grown with the core which decouples once the velocity dependence kicks in. The second exists only if the core forms in the SMFP, the initial NFW region
with local $K_n<1$, of mass $M_{\rm S,N}$. In the first case, the SMFP region freezes once the velocity dependence is steep, taking the core mass at SMFP entry from $M_{\rm GR}$ and undoing any extra mass loss then becomes a good proxy for the final SMFP mass. From our runs, the transition effects into runaway collapse make the SMFP region freeze at $\simeq0.8$ times the King mass.
In the second case the core forms inside an SMFP region that already exists in the initial halo, if the velocity dependence is already steep when the core forms ($v_0<v_{c,0}$), this region decouples and freezes immediately. If $\hat\sigma$ is instead nearly constant when the core forms the envelope is shed as for the constant cross section case and we recover the equation from the first case. The core formation process reshapes the initial SMFP region such that it keeps a fraction $\simeq0.69$ of its initial mass. The SMFP equation then becomes
\begin{equation}
\begin{split}
    M_{\rm SMFP}\simeq\max\Big[\,&0.8\,M_{\rm GR}\left(\frac{0.3c}{\max(v_0,v_e)}\right)^{2.39},\\
    &0.69\,M_{\rm S,N}\,\Theta(v_{c,0}-v_0)\Big]\,,
\end{split}
\label{eq:M_SMFP_vdep}
\end{equation}
where $\Theta$ is the Heaviside step function, so the envelope term contributes only when $v_0<v_{c,0}$.

Eqs.~\eqref{eq:tGR_vdep}, \eqref{eq:MGR_vdep} and \eqref{eq:M_SMFP_vdep} reproduce $t_{\rm GR}$, $M_{\rm GR}$ and $M_{\rm SMFP}$ to within $12\%$, $22\%$ and $33\%$, respectively.

\bibliographystyle{apsrev4-2}
\bibliography{references-used}

\end{document}